\documentclass[11pt,a4paper]{article}
\usepackage[margin=26mm,top=23mm,bottom=23mm,headheight=14pt]{geometry}
\usepackage[T1]{fontenc}
\usepackage{amsmath,amsthm,amssymb}
\usepackage{newtxtext,newtxmath}
\usepackage{microtype,enumitem,xcolor,booktabs,tikz,fancyhdr}
\definecolor{ink}{HTML}{173650}
\definecolor{teal}{HTML}{006D70}
\definecolor{rust}{HTML}{A34323}
\colorlet{sea}{teal}
\newcommand{\id}{\mathrm{id}}
\usepackage[colorlinks,linkcolor=teal,urlcolor=teal,citecolor=teal,pdftitle={The Amadio-Curien problem}]{hyperref}
\setlist{itemsep=2pt,topsep=4pt}
\newtheorem{theorem}{Theorem}[section]
\newtheorem{lemma}[theorem]{Lemma}
\newtheorem{proposition}[theorem]{Proposition}

\theoremstyle{definition}

\DeclareMathOperator{\mub}{mub}
\DeclareMathOperator{\cl}{cl}
\newcommand{\es}[1]{\operatorname{End}_s(#1)}
\newcommand{\kk}{\mathrm K}
\newcommand{\dd}{\mathord\downarrow}
\newcommand{\uu}{\mathord\uparrow}

\newcommand{\mi}{(\mathrm{MI})^\infty}
\newcommand{\st}{\leq_{\rm s}}
\newcommand{\arr}{\to_{\rm s}}

\newcommand{\J}{\mathrm J}

\newcommand{\flatthree}{\mathbb F}
\newcommand{\step}[2]{\langle #1,#2\rangle}
\newcommand{\two}{\mathbf 2}
\newcommand{\SB}{\mathbf{SB}}
\usetikzlibrary{arrows.meta,positioning,calc,fit,backgrounds}
\begin{document}
\thispagestyle{plain}
\par\vspace{10pt}
{\centering\huge\bfseries\color{ink}
The Amadio--Curien problem\par}
\vskip 3mm
{\centering
Yuxu Chen\par}
{\centering
School of Mathematics, Sichuan University\par}

\vspace{7pt}
\begin{abstract}
For a pointed meet-cpo $D$, form $D_{i+1}$ from $D_i$ by taking the
Scott-continuous, conditionally multiplicative endomaps in Berry's
stable order, starting with $D_0=D$. We prove that $D$ is a countably
based stable bifinite if and only if $D_3$ is $\omega$-algebraic.
Consequently the countably based stable bifinites form the largest
cartesian closed full subcategory of the $\omega$-algebraic meet-cpos
with stable maps. This answers the question of Amadio and Curien for
both conventional meanings of stability. The key step constructs a
finite test from an assumed infinite closure of compact elements of
$D$. Such a closure would allow the compact elements of $D_3$ to code
all subsets of the natural numbers. We also give a countable
bounded-complete example with finite principal ideals for which
$D_1$ is $\omega$-algebraic, yet $D$ fails $(\mathrm{MI})^\infty$
and $D_2$ has at least continuum many compact elements.
\end{abstract}

\section{The question}
Do the countably based stable bifinites form the largest
cartesian closed full subcategory of the $\omega$-algebraic
meet-cpos with stable maps? Amadio raised this question in~\cite{Am}.
It appears in Amadio and Curien~\cite[\S12.4, after Exercise 12.4.11]{AC}. In a cartesian closed
category, a function space is itself an object, available as an
argument of higher types. We give an affirmative answer by showing
that one such type already detects stable bifiniteness.

We use pointed dcpos and nonempty directed sets. A \emph{meet-cpo}
has binary meets of compatible elements, meaning elements with a
common upper bound, and
$x\wedge\sup A=\sup_{a\in A}(x\wedge a)$ whenever $A$ is directed
and $x$ is compatible with $\sup A$. An $\omega$-algebraic cpo is
algebraic with countably many compact elements. Write $\kk(D)$ for
these elements. Following Zhang and Jiang~\cite{ZJ}, we call a
Scott-continuous map \emph{stable} if it preserves compatible binary
meets. These are the conditionally multiplicative maps of~\cite[\S12.1]{AC}.
In $[D\arr E]$ the stable order is given by
\[
 f\st g\quad\Longleftrightarrow\quad
 f\le g\text{ pointwise and }\quad
 f(x)=f(y)\wedge g(x)\quad(x\le y).
\]
Write $\es D=[D\arr D]$. A \emph{stable projection} is a stable
map $p\st\mathrm{id}_D$. Such a map fixes every element below any
value of $p$, so $p^2=p$. A meet-cpo is \emph{stably bifinite} if
all its finite-image stable projections form a directed set with
supremum $\mathrm{id}_D$ in the stable order. We write $\SB$ for the
full subcategory of the $\omega$-algebraic meet-cpos that are stably
bifinite.

\begin{theorem}\label{thm:iter}
For any meet-cpo $D$, put $D_0=D$ and $D_{i+1}=\es{D_i}$. Then
\[
                        D\in\SB
          \quad\Longleftrightarrow\quad
                        D_3\text{ is }\omega\text{-algebraic}.
\]
\end{theorem}

\begin{theorem}\label{thm:ccc}
Every cartesian closed full subcategory of the $\omega$-algebraic
meet-cpos with stable maps is contained in $\SB$. Hence $\SB$ is the
largest such subcategory. The same holds for stability defined by
least inputs as in~\cite[Definition 12.2.1]{AC}.
\end{theorem}

How much closure under higher types is needed? Amadio and
Curien~\cite[p.~322]{AC} also discuss the necessity of $\mi$.
This property says that starting with any finite set of compact
elements, closing downwards and under all minimal upper bounds of
finite subsets yields a finite set. We address specifically the
implication with hypotheses on $D$ and $D_1$ alone.

\newpage
\begin{theorem}\label{thm:single}
There exists a countable bounded-complete meet-cpo $D$ of height
two with every element compact and every principal ideal finite,
such that
\begin{enumerate}[label=\textup{(\roman*)}]
\item $D$ fails $\mi$ and is not stably bifinite,
\item $D_1$ is an $\omega$-algebraic meet-cpo, and
\item $D_2$ has at least $2^{\aleph_0}$ compact elements.
\end{enumerate}
All three assertions hold under both conventions on stable maps.
\end{theorem}

Amadio's necessary conditions and the finite antichain theorem of
Zhang and Jiang~\cite{ZJ} force the principal ideal of every compact
element to be finite. The remaining difficulty is the alternation
of downward closure and the formation of minimal upper bounds. Even
if each operation takes finite sets to finite sets, iteration can
continue indefinitely. Jiang and Zhang~\cite{JZ} studied obstructions
involving weak distributivity. Xi, He and Yang~\cite{XHY} and
Xi, Yang and Kou~\cite{XYK} established maximality by testing against
particular finite nondistributive orders. In the latter result the
test is the five-element diamond $M_3$. Maximality excludes proper
extensions of $\SB$. The original question also concerns
categories which omit the test object. See Li, Xi, Yang and
Zhu~\cite{LX} for a recent discussion.

We construct the required finite tests from the domain $D$. An
infinite closure would yield a finite tree in which two inputs
together force an output of the same type, although neither alone
does. Sections~\ref{sec:closures}--\ref{sec:descent} prove this by
tracking classes of join-irreducible elements as the bottom is raised.

The rest of the proof turns this implication into a contradiction
to countability. Section~\ref{sec:transfer} explains how a finite
test can force infinitely many step functions, and how to read an
arbitrary subset of them from a compact element. We use two ways to
obtain the steps within the prescribed three iterations. When $D$
has no finite cofinal subset, it provides enough incompatible
arguments to encode a finite lattice of sections
(Sections~\ref{sec:graph}--\ref{sec:assembly}). When $D$ has a
finite cofinal subset, we can choose a cone in which the original
implication leads directly to an atom (Section~\ref{sec:finitecover}).
Section~\ref{sec:category} derives the categorical result.
Section~\ref{sec:one} proves Theorem~\ref{thm:single} by classifying
the compact stable endomaps of an incidence poset.

\section{Compact elements and stable order}\label{sec:structural}

Put $\kk_X(x)=\kk(X)\cap\dd x$. In an algebraic $X$ this set is
directed with supremum $x$. Write $f\le_{\rm pt}g$ for pointwise
comparison. We use the cartesian
closed structure of meet-cpos and conditionally multiplicative maps
\cite[Theorem 12.1.9]{AC}. Products have the coordinatewise order.
In $[X\arr Y]$, directed suprema and compatible meets are pointwise.
In particular, for $f,g\st h$,
\[
 f\st g\ \Longleftrightarrow\ f\le_{\rm pt}g,\qquad
 f(y)=g(y)\ \Longrightarrow\ f|_{\dd y}=g|_{\dd y}.
\]
Indeed, if $x\le y$ and $f\le_{\rm pt}g$, then
$f(x)\le f(y)\wedge g(x)\le f(y)\wedge h(x)=f(x)$.
The second assertion follows from the two equalities
$f(x)=f(y)\wedge h(x)$ and $g(x)=g(y)\wedge h(x)$.

For later use, if $P\st\id_X$ and $s\le t$, then
$P(s)=s\wedge P(t)$. Taking $s=P(t)$ gives $P^2=P$.
In particular $\dd P(t)$ consists of fixed points of $P$.

\begin{lemma}\label{lem:detect}
Let $f\in[X\arr Y]$ take compact values at a finite set $S$ of
arguments. If every $g\st f$ agreeing there with $f$ equals $f$,
then $f$ is compact.
\end{lemma}
\begin{proof}
Let $\mathcal F\subseteq[X\arr Y]$ be directed with $f\st\sup\mathcal F$.
For $g\in\mathcal F$ put $h_g=f\wedge g$. The family $(h_g)$ is
directed and
\[
 \sup_{g\in\mathcal F}h_g=f\wedge\sup\mathcal F=f.
\]
For each $s\in S$, compactness of $f(s)=\sup_g h_g(s)$ gives
$g_s\in\mathcal F$ with $h_{g_s}(s)=f(s)$. Choose $g\in\mathcal F$
above all $g_s$, using nonemptiness if $S=\varnothing$.
Then $h_g\st f$ and $h_g|_S=f|_S$. Hence $f=h_g\st g$.
\end{proof}

For $d\in\kk(X)$ and $a\le b$ in $Y$, let $\sigma_d^{a,b}$ take
value $b$ on $\uu d$ and $a$ elsewhere. For a directed set $A$
and compatible $s,t$ we have
\[
 d\le\sup A\ \Longleftrightarrow\ (\exists x\in A)\ d\le x,\qquad
 d\le s\wedge t\ \Longleftrightarrow\ d\le s\ \text{and}\ d\le t.
\]
Thus $\sigma_d^{a,b}$ is stable. If $a,b$ are compact,
Lemma~\ref{lem:detect} applies with $S=\{\bot,d\}$. Indeed, for
$g\st\sigma_d^{a,b}$ agreeing on $S$, take $s=d$ if $d\le t$ and
$s=\bot$ otherwise. Then $s\le t$ and
$\sigma_d^{a,b}(t)=g(s)\le g(t)\le\sigma_d^{a,b}(t)$.
Lemma~\ref{lem:twovalues} removes the compactness assumption on $a$.
For finite $X$ the same test with $S=X$ proves compactness of
every stable map with compact values.

Write $\bar y$ for the constant map with value $y$. If $g\st\bar y$,
then $g(\bot)=g(x)\wedge y=g(x)$ for all $x$. Consequently
$y\mapsto\bar y$ is an order embedding with lower image, and
\[
 \bar y\in\kk([X\arr Y])\quad\Longleftrightarrow\quad y\in\kk(Y).
\]
For necessity apply compactness to the constants over a directed
family in $Y$. For sufficiency use Lemma~\ref{lem:detect} at $\bot$.
If $[X\arr Y]$ is $\omega$-algebraic, evaluation at $\bot$ maps
the compact approximants of $\bar y$ onto $\kk_Y(y)$, with supremum
$y$. The embedding on compacts gives countability. In particular,
$\omega$-algebraicity descends from $D_3$ to every $D_i$ with $i<3$.

Write $\mub_D(S)$ for the set of all minimal upper bounds of $S$.
Property M requires this set to be finite and complete for finite
$S\subseteq\kk(D)$, where completeness means each upper bound of $S$
dominates a minimal one. If $m,n\in\mub_D(S)$ have a common upper
bound, then $m\wedge n$ bounds $S$, so $m=m\wedge n=n$.
Under M, each upper bound $w$ therefore dominates a unique member
$m$ of $\mub_D(S)$. Applying completeness below each upper bound
$t\le w$ gives $m\le t$. We write $m=\bigvee_w S$.
If $D$ is algebraic and $S\subseteq\kk(D)$ is finite, every
$m\in\mub_D(S)$ is compact even without M. Directedness of
$\kk_D(m)$ gives
$a\in\kk_D(m)$ bounding $S$, whence $m=a$ by minimality.

Property I, or \emph{finitariness}, requires $\dd d$ to be finite
for $d\in\kk(D)$. If $D$ is algebraic and $x\le d$, then
$x=\max\kk_D(x)$ under I, since this directed set is finite.
Thus $\dd d\subseteq\kk(D)$. In a meet-cpo, $\dd d$ is then a
finite lattice, with joins given by meets of the sets of upper bounds
in $\dd d$.

We give the reduction to M and I with the number of iterates made
explicit. The first two conditions in the proof below are due to
Amadio. The antichain argument of Zhang and Jiang~\cite[\S4]{ZJ}
can here be carried out with maps having just two values.

\begin{lemma}\label{lem:structural}
If $X$ and $\es X$ are $\omega$-algebraic meet-cpos, then $X$ has M
and $\kk(X)\cap\dd d$ has no infinite strictly decreasing or strictly
increasing chain for $d\in\kk(X)$. If, in addition, $\es X$ has M,
then $X$ has I.
\end{lemma}
\begin{proof}
Fix $d\in\kk(X)$. For $f\in\es X$ with $f(d)=d$,
\[
 d=\sup_{g\in\kk_{\es X}(f)}g(d).
\]
Some $g\in\kk_{\es X}(f)$ satisfies $g(d)=d$, hence
$g|_{\dd d}=f|_{\dd d}$. It follows that
\[
 \bigl|\{f|_{\dd d}:f\in\es X,\ f(d)=d\}\bigr|
 \le |\kk(\es X)|\le\aleph_0.                                      \tag{*}
\]

\emph{Chain conditions.}
Suppose $\kk_X(d)$ contains an infinite strictly monotone sequence.
Discarding its first term if necessary, write it as $(d_n)_{n\ge0}$
with $\bot<d_n<d$. For $H\subseteq\mathbb N$ set
\[
 C_H=\{\bot,d\}\cup\{d_n:n\in H\},\qquad
 f_H(x)=\sup(C_H\cap\dd x).
\]
This is a monotone map. For directed $A\subseteq X$,
$C_H\cap\dd\sup A=\bigcup_{x\in A}(C_H\cap\dd x)$ by compactness,
so $f_H(\sup A)=\sup f_H(A)$. For compatible $x,y$, the two initial
segments $C_H\cap\dd x$ and $C_H\cap\dd y$ are nested. Their
intersection is $C_H\cap\dd(x\wedge y)$, giving
$f_H(x\wedge y)=f_H(x)\wedge f_H(y)$. For $t\in\kk(X)$,
compactness applied to the nonempty chain $C_H\cap\dd t$ yields
\[
 f_H(t)=t\quad\Longleftrightarrow\quad t\in C_H.
\]
Hence all $f_H$ fix $d$, and their restrictions to $\dd d$
distinguish the sets $H$, contradicting~$(*)$.

\emph{Property M.}
Let $S\subseteq\kk(X)$ be finite and let $w$ bound $S$.
The set of upper bounds of $S$ in $\kk_X(w)$ is nonempty by
algebraicity. It has a minimal member $m$ by the descending chain
condition, applied below any one member. If $t\le m$ bounds $S$,
some $a\in\kk_X(t)$ bounds $S$, so $m=a=t$. This proves completeness.

Suppose $M=\mub_X\{a,b\}$ is infinite for compact $a,b$.
Then $a,b$ are incomparable and compatible. For each common upper
bound $x$ write $\mu(x)$ for the unique member of $M$ below $x$.
If $x\le y$ are such bounds, $\mu(x)=\mu(y)$.
Choose distinct $m_0,m_1\in M$.
For $\varepsilon:M\to\{0,1\}$ put $T(x)=\{a,b\}\cap\dd x$ and define
\[
 f_\varepsilon(x)=
 \begin{cases}
 a\wedge b&T(x)=\varnothing,\\
 t&T(x)=\{t\},\\
 m_{\varepsilon(\mu(x))}&T(x)=\{a,b\}.
 \end{cases}
\]
On each $\dd w$ the last case, if attained, has a single value above
$a,b$. The table is monotone and sends intersections to meets, since
the only incomparable test sets are $\{a\},\{b\}$.
For $x,y\le w$, $T(x\wedge y)=T(x)\cap T(y)$, so
$f_\varepsilon(x\wedge y)=f_\varepsilon(x)\wedge f_\varepsilon(y)$.
For directed $A$, compactness of $a,b$ gives $x\in A$ with
$T(x)=T(\sup A)$, hence $f_\varepsilon(x)=f_\varepsilon(\sup A)$.
By algebraicity of $\es X$ and compactness of $a,b$, some compact
$g\st f_\varepsilon$ fixes both $a,b$. For $m\in M$,
\[
 a,b\le g(m)\le m_{\varepsilon(m)}
 \quad\Longrightarrow\quad g(m)=m_{\varepsilon(m)}.
\]
Distinct $\varepsilon$ therefore require distinct compact maps, a
contradiction. For finite $S\subseteq\kk(X)$ and $a\in\kk(X)$,
\[
 \mub_X(S\cup\{a\})
 \subseteq\bigcup_{m\in\mub_X(S)}\mub_X\{m,a\}.
\]
Indeed, below any member $w$ of the left side take $m=\bigvee_w S$.
Any upper bound of $m,a$ below $w$ bounds $S\cup\{a\}$ and equals $w$.
All such $m$ are compact. Induction from $\mub_X(\varnothing)=\{\bot\}$
now proves finiteness.

\emph{Property I.}
Assume M in $\es X$ and suppose I fails in $X$. By the descending
chain condition choose $d$ minimal among compacts with $\dd d$
infinite. For $x\le d$, the ascending chain condition gives a maximal member of $\kk_X(x)$, necessarily its greatest
member by directedness. Hence $x$ is compact. Choose $b<d$ maximal
with $[b,d]$ infinite. For $b<t<d$ both $\dd t$ and $[t,d]$ are
finite by the respective minimality and maximality conditions.
Let $C$ be the set of covers of $b$ below $d$. The descending chain
condition gives
\[
 (b,d]=\bigcup_{a\in C}[a,d].
\]
Since $d$ does not cover $b$, every interval in this union is finite,
so $C$ is infinite. Fix $u\in C$. The set
$\bigcup_{u\le t<d}\dd t$ is finite, as $[u,d]$ and every $\dd t$
with $u\le t<d$ are finite. Choose $v\in C$ outside this union.
Then $u\vee_d v=d$, and any two distinct members of $C$ meet at $b$.

Put $f_{r,s}=\sigma_d^{r,s}$ for $r\le s\le d$.
For $a\in C\setminus\{u,v\}$ and $t\in\{u,v\}$,
$f_{b,t}\st f_{a,d}$, since the restriction across the threshold
is $t\wedge a=b$. If $f_{b,u},f_{b,v}\st g\st f_{a,d}$, then
\[
 d=u\vee_d v\le g(d)\le d,\qquad
 g(\bot)=g(d)\wedge f_{a,d}(\bot)=a .
\]
Monotonicity gives $g=f_{a,d}$. The compact pair $f_{b,u},f_{b,v}$
therefore has infinitely many distinct minimal upper bounds,
contrary to M in $\es X$.
\end{proof}

For the reverse implication of Theorem~\ref{thm:iter} assume through
Section~\ref{sec:finitecover} that $D_3$ is $\omega$-algebraic.
By the constant-map argument all $D_i$ with $0\le i\le3$ are
$\omega$-algebraic. Apply Lemma~\ref{lem:structural} to
$(D_i,D_{i+1})$ for $0\le i\le2$, and use M in $D_{i+1}$ for $i=0,1$.
This gives
\[
 D_i\text{ has M}\quad(0\le i\le2),\qquad
 D_i\text{ has I}\quad(0\le i\le1).
\]
In particular, we do not assume I for $D_2$.

For a domain $X$ with M and I write $\cl_X(S)$ for the smallest subset
of $\kk(X)$ containing $S$ and closed downwards and under all minimal
upper bounds of finite families, including the empty family. We call
such subsets \emph{closed} and a closure of a finite set \emph{finitely
generated}. More explicitly, set $S_0=S\cup\{\bot\}$ and
\[
 S_{n+1}=\bigcup_{a\in S_n}\dd a
          \ \cup\!\!\bigcup_{a,b\in S_n}\mub_X\{a,b\}.
\]
Then $\cl_X(S)=\bigcup_{n\ge0}S_n$. Indeed, the union is lower and
closed under binary minimal upper bounds. If $w\in\mub_X\{a_1,\ldots,a_k\}$
with all $a_i$ in the union, put $t_0=\bot$ and
$t_i=t_{i-1}\vee_w a_i$. Each $t_i$ belongs to the union, and
$t_k=w$ by minimality. The reverse inclusion follows by induction.
Our aim is to prove
\[
   S\subseteq\kk(D)\text{ finite}\quad\Longrightarrow\quad
                    \cl_D(S)\text{ finite}.                 \tag{$\mathrm{MI}^{\infty}$}
\]
This is the characterization of stable bifiniteness
in~\cite[Theorem 12.4.10]{AC}. Its sufficient direction also follows
from the projections in Lemma~\ref{lem:finite} below.

\section{Closed subsets and the space of intervals}\label{sec:closures}

Write $E\triangleleft W$ if stable maps $i:E\to W$ and $r:W\to E$
satisfy $ri=\id_E$. Retractions compose. Composition and currying
give stable maps
\[
 \begin{aligned}
 {[E\arr Z]}&\longrightarrow[W\arr Z]\longrightarrow[E\arr Z],
 & f&\longmapsto fr\longmapsto fri=f,\\
 {[Z\arr E]}&\longrightarrow[Z\arr W]\longrightarrow[Z\arr E],
 & g&\longmapsto ig\longmapsto rig=g .
 \end{aligned}
\]
These retractions are taken in the ambient category of meet-cpos.

\begin{lemma}\label{lem:transfer}
Let $E\triangleleft W$ and suppose $\es W$ is algebraic and finitary.
Given finitely many compact elements of $E$, there is a stable
$P\st\mathrm{id}_E$ fixing all of them with $\dd P$ finite in $\es E$.
\end{lemma}
\begin{proof}
Define $I:\es E\to\es W$ and $R:\es W\to\es E$ by
$I(v)=ivr$ and $R(f)=rfi$. Both maps are stable and $RI=\id_{\es E}$.
For $\mathcal F=\kk_{\es W}(ir)$, algebraicity and continuity give
\[
 \sup_{f\in\mathcal F}R(f)=R(ir)=\id_E.
\]
For each prescribed compact $a$, some $f_a\in\mathcal F$ satisfies
$a\le R(f_a)(a)\le a$. Choose $f\in\mathcal F$ above all $f_a$ and
put $P=R(f)$. For $v\st P$ we have $I(v)\st I(\id_E)=ir$ and
$f\st ir$, whence
\[
 R(f\wedge I(v))=R(f)\wedge RI(v)=P\wedge v=v.
\]
Thus $\dd P=R(\dd f)$, which is finite by I in $\es W$.
\end{proof}

For $P\st\id_E$ write $\operatorname{Fix}(P)=\{x:P(x)=x\}$.
This set is lower by $P(s)=s\wedge P(t)$ for $s\le t$.
If $A\subseteq\operatorname{Fix}(P)$ and $m\in\mub_E(A)$, then
$a=P(a)\le P(m)\le m$ for every $a\in A$, so $P(m)=m$.

\begin{lemma}\label{lem:finite}
Under the hypotheses of Lemma~\ref{lem:transfer}, let $E$ be algebraic
with M and I. A finitely generated closed subset of $\kk(E)$ has only
finitely many closed subsets. Each is itself finitely generated.
\end{lemma}
\begin{proof}
Write $B=\cl_E(S)$ with $S$ finite. Lemma~\ref{lem:transfer}
gives $P\st\id_E$ with $S\subseteq\operatorname{Fix}(P)$ and
$\dd P$ finite. Hence $B\subseteq\operatorname{Fix}(P)$.
For each closed $A\subseteq B$ put
\[
 A_t=A\cap\dd t,\qquad p_A(t)=\sup A_t .
\]
We have $\bot\in A_t$ and $a,b\in A_t\Rightarrow a\vee_t b\in A_t$.
Thus $A_t$ is directed. The map $p_A$ is monotone and
$A_{\sup L}=\bigcup_{t\in L}A_t$ for directed $L$ by compactness,
so $p_A(\sup L)=\sup p_A(L)$. If $s\le t$, then
\[
 p_A(t)\wedge s=\sup_{a\in A_t}(a\wedge s)=\sup A_s=p_A(s).
\]
Indeed, $a\wedge s\in A_s$ by I and lower closure, and each
$b\in A_s$ occurs with $a=b$. For $s,t\le w$ it follows that
$p_A(s)\wedge p_A(t)=p_A(w)\wedge(s\wedge t)=p_A(s\wedge t)$.
Thus $p_A\st\id_E$. Since $a=P(a)\le P(t)$ for $a\in A_t$,
we have $p_A\le_{\rm pt}P$ and hence $p_A\st P$.

For $x\in\kk(E)$, compactness gives
\[
 p_A(x)=x\quad\Longleftrightarrow\quad
 (\exists a\in A_x)\ x\le a\quad\Longleftrightarrow\quad x\in A .
\]
Thus $A\mapsto p_A$ injects the closed subsets of $B$ into $\dd P$.
For each such $A$, the family of $\cl_E(F)$ with $F\subseteq A$
finite is directed under inclusion, has union $A$, and is finite
by the injection. Its greatest member is $A$.
\end{proof}

Suppose every finite subset of $\kk(D)$ has finite closure. For finite
closed $A$, $p_A(t)=\max A_t$, so $p_A(D)=A$.
If $A\subseteq B$ then $p_A\le_{\rm pt}p_B$, hence $p_A\st p_B$.
The projection for $\cl_D(A\cup B)$ bounds both projections. For
$x\in D$ and $a\in\kk_D(x)$,
$a\le p_{\cl_D(\{a\})}(x)\le x$, so $\sup_A p_A=\id_D$.

For any finite-image stable projection $q$, any directed $L$ and
any $q(x)\le\sup L$,
\[
 q(x)=q^2(x)\le q(\sup L)=\sup q(L)=q(y)\le y
 \quad\text{for some }y\in L,
\]
since $q(L)$ is finite and directed. Hence $q(D)\subseteq\kk(D)$.
Taking $A=\cl_D(q(D))$ gives $q(x)\in A_x$ for all $x$, so
$q\st p_A$. Thus the family $(p_A)$ is cofinal among all finite-image
stable projections. This proves $D\in\SB$ under the standing
assumption of $\omega$-algebraicity.

For $c\in\kk(D)$ let $X=\uu c$. The inclusion and the retraction
$r_c:D\to X$ given by $r_c(t)=t$ on $X$ and $r_c(t)=c$ off $X$
exhibit $X\triangleleft D$.
Indeed, for directed $L$ with $c\le\sup L$, the set $L\cap X$ is
cofinal in $L$ by compactness. Otherwise $r_c(L)=\{c\}$.
For compatible $s,t$ the meet is in $X$ precisely when both arguments
are in $X$, which gives $r_c(s\wedge t)=r_c(s)\wedge r_c(t)$.
For $x\in X$, $\kk_D(x)\cap X$ is cofinal in $\kk_D(x)$ and
consists of compacts of $X$. Its supremum is $x$, so
$\kk(X)=\kk(D)\cap X$. Property I follows by restriction, and M follows
from $\mub_X(S)=\mub_D(S)$ for nonempty $S\subseteq X$ and
$\mub_X(\varnothing)=\{c\}$.

The bottom of $X$ is $c$. Since $D_1$ is algebraic and has I,
Lemma~\ref{lem:finite} applies to $X\triangleleft D$.

Write $\Box X=[\two\arr X]$, where $\two=\{0<1\}$.
To apply Lemma~\ref{lem:finite} with $E=W=\Box X$ we need
algebraicity and I for $\es{\Box X}$. We first determine the
compact elements and minimal upper bounds in $\Box X$.

\begin{lemma}\label{lem:interval}
$\Box X$ is algebraic with M and I. Write its members as intervals
$[b,w]$ giving the two function values with $b\le w$.
Such an interval is compact exactly when $w$ is compact. If
$B\subseteq\kk(X)$ is closed and finitely generated, then so is
\[
                 \widehat B=\{[b,w]\in\Box X:w\in B\}.
\]
\end{lemma}
\begin{proof}
By the stable order equation,
\[
 [r,a]\st[b,w]\quad\Longleftrightarrow\quad
 a\le w\ \text{ and }\ r=a\wedge b .
\]
Evaluation at $1$ is an order isomorphism $\dd[b,w]\to\dd w$
with inverse $\iota_{b,w}(a)=[b\wedge a,a]$. For $a\in\kk_X(w)$,
$\iota_{b,w}(a)$ is compact by Lemma~\ref{lem:detect} with test
$\{1\}$, since its top value determines every element below it
having that value. Meet continuity gives
\[
 \sup_{a\in\kk_X(w)}\iota_{b,w}(a)=[b,w].
\]
This proves algebraicity. If $[b,w]$ is compact the supremum is
attained, so $w$ is compact. The ideal isomorphism now gives I.

Let $\{[r_i,a_i]:i\in F\}$ be a finite family of compact intervals
bounded by $[b,w]$. Its least upper bound in $\dd[b,w]$ is
$\iota_{b,w}(\bigvee_w\{a_i:i\in F\})$. This is a minimal upper bound
in $\Box X$, and equals $[b,w]$ if $[b,w]$ is minimal. Thus the top
of every minimal upper bound belongs to $\mub_X\{a_i:i\in F\}$.
There are finitely many such tops by M and finitely many choices of
lower endpoint for each by I. This proves M and, together with the
comparison formula, closedness of $\widehat B$.

Let $B=\cl_X(S)$ for finite $S$ and put
$A=\cl_{\Box X}(\{[r,s]:s\in S,\ c\le r\le s\})$.
The generating set is finite by I and $A\subseteq\widehat B$.
Put $B'=\{w\in B:[b,w]\in A\text{ for every }c\le b\le w\}$.
Then $S\subseteq B'$ and $B'$ is lower, since
$[r,a]\st[r,w]$ for $r\le a\le w$.
If $w\in\mub_X\{a_i:i\in F\}$ with each $a_i\in B'$, then for
$c\le b\le w$ the intervals $[b\wedge a_i,a_i]$ belong to $A$.
Their least upper bound in $\dd[b,w]$ is $[b,w]$, hence $[b,w]\in A$.
This includes $F=\varnothing$. Thus $B'=B$ and $A=\widehat B$.
\end{proof}

\begin{lemma}\label{lem:boxbound}
Let $W$ and $\es W$ be $\omega$-algebraic. If
$\Box E\triangleleft W$ for a meet-cpo $E$, then $E$ is
$\omega$-algebraic and has M and I.
\end{lemma}
\begin{proof}
By Lemma~\ref{lem:structural}, $W$ has M and $\kk_W(k)$ satisfies
both chain conditions for every $k\in\kk(W)$. If $t\le k$, then
$\kk_W(t)$ has a maximal element by the ascending chain condition.
Directedness makes it the greatest element, so it equals $t$.
Consequently $\dd k=\kk_W(k)$.

\emph{Retractions.}
Let $U\triangleleft W$ via $i,r$. For $x\in U$,
\[
 x=\sup\{r(k):k\in\kk_W(i(x))\}.
\]
If $x$ is compact, choose $k\in\kk_W(i(x))$ with $r(k)=x$.
Conversely, if $l\in\kk(W)$, $r(l)=y$ and $l\le i(y)$, then
$y$ is compact. Indeed, for directed $L\subseteq U$,
\[
 y\le\sup L\ \Longrightarrow\ l\le i(y)\le\sup i(L)
 \ \Longrightarrow\ (\exists t\in L)\ l\le i(t)
 \ \Longrightarrow\ (\exists t\in L)\ y\le t .
\]
Now fix $k\in\kk_W(i(x))$. For $y\le r(k)$ put $l_y=k\wedge i(y)$.
Both factors lie below $i(x)$, and $l_y\le k$ is compact. Since
$r(l_y)=r(k)\wedge y=y$ and $l_y\le i(y)$, the converse applies.
In particular $r(k)$ is compact. Conversely, each $y\in\kk_U(x)$
has a compact lift $l\le i(y)\le i(x)$ with $r(l)=y$. Thus
\[
 \kk_U(x)=r\bigl(\kk_W(i(x))\bigr).
\]
The right side is directed with supremum $x$, and
$\kk(U)\subseteq r(\kk(W))$ is countable. For compact $x$ choose
$k$ with $r(k)=x$ as above. The monotone map $y\mapsto l_y$ from
$\dd x$ to $\dd k$ has left inverse $r$ there. It is an order
embedding, so both chain conditions hold in $\dd x$.

\emph{Property M.}
For finite $S\subseteq\kk(U)$ choose $k_s\in\kk_W(i(s))$ with
$r(k_s)=s$ for each $s\in S$. The set
\[
 C=r\bigl(\mub_W\{k_s:s\in S\}\bigr)
\]
is a finite set of upper bounds of $S$. If $z$ bounds $S$, then
$i(z)$ bounds all $k_s$. By M in $W$, some $c\in C$ satisfies
$c\le z$. Thus the minimal elements of $C$ are exactly
$\mub_U(S)$. Indeed, any strictly smaller upper bound of $S$ would
itself dominate a member of $C$. Finiteness of $C$ gives completeness,
including when $S=\varnothing$.

\emph{Property I for $E$.}
Apply the preceding argument to $U=\Box E$ and $U=E$, using
$E\triangleleft\Box E$ by constants and evaluation. Suppose I fails
in $E$. The cover construction in the proof of
Lemma~\ref{lem:structural} uses only the two chain conditions below
compacts and compactness of all elements of those ideals. It gives
a compact $d$, an element $b<d$ and infinitely many covers of $b$
below $d$, two of which, $u,v$, satisfy $u\vee_d v=d$.
For any other such cover $a$ we have $u\wedge a=v\wedge a=b$.
The intervals $[b,u],[b,v]$ are compact by Lemma~\ref{lem:detect}
with test set $\two$, and both lie stably below $[a,d]$.
If $[b,u],[b,v]\st[t,w]\st[a,d]$, the interval comparison gives
\[
 d=u\vee_d v\le w\le d,\qquad t=w\wedge a=a .
\]
Hence all these distinct $[a,d]$ are minimal upper bounds of the
same compact pair, contradicting M in $\Box E$.
\end{proof}

\begin{lemma}\label{lem:square}
If $D$ has an infinite finitely generated closed subset of compacts,
then $\two\times\two\triangleleft D$. For each cone $X=\uu c$ with
$c$ compact, $\es{\Box X}$ is then algebraic and finitary.
\end{lemma}
\begin{proof}
Write $B_0=\cl_D(S)$ with $S$ finite and $B_0$ infinite.
If every compatible pair of compacts were comparable, then
$\{\bot\}\cup\bigcup_{s\in S}\dd s$ would be closed. Indeed, any
nonempty bounded finite subset would be a chain with its maximum
as its unique minimal upper bound. This set is finite by I,
contrary to the choice of $B_0$.

Take incomparable compacts $x,y\le w$ and define
$i:\two^2\to D$ and $r:D\to\two^2$ by
\[
 \begin{array}{c|cccc}
 t&(0,0)&(1,0)&(0,1)&(1,1)\\ \hline
 i(t)&x\wedge y&x&y&w
 \end{array}
 \qquad
 r(z)=(\mathbf1_{\uu x}(z),\mathbf1_{\uu y}(z)).
\]
The map $i$ is monotone and preserves the meet of the only
incomparable pair. Its domain is finite, so $i$ is stable.
The compact threshold tests give stability of $r$, and
incomparability gives $ri=\id_{\two^2}$.
Since $\two\triangleleft\two^2$ via $t\mapsto(t,0)$ and the first
projection, for $X=\uu c\triangleleft D$ we obtain
\[
 \Box X\triangleleft D_1,\qquad
 \Box(\Box X)\cong[\two^2\arr X]\triangleleft D_1 .
\]
Exchanging the two arguments and applying these retractions gives
\[
 \Box(\es{\Box X})\cong[\Box X\arr\Box(\Box X)]
       \triangleleft[D_1\arr D_1]=D_2 .
\]
Now $D_2$ and $\es{D_2}=D_3$ are $\omega$-algebraic.
Lemma~\ref{lem:boxbound} with $W=D_2$ and $E=\es{\Box X}$ proves
the assertion.
\end{proof}

For the rest of the reverse implication suppose, towards a
contradiction, that $B_0=\cl_D(S_0)$ is infinite for some finite
$S_0\subseteq\kk(D)$. For $c\in\kk(D)$ put $X=\uu c$ and let
$B\subseteq\kk(X)$ be closed and finitely generated.
Lemma~\ref{lem:finite} applies to $X\triangleleft D$ and, by
Lemmas~\ref{lem:interval} and~\ref{lem:square}, to
$\Box X\triangleleft\Box X$.

Write $\J_c(B)$ for those $p\in B$ with a greatest strict predecessor
$p^-$ in $[c,p]$. These are precisely the nonbottom join-irreducibles
of the local lattices $[c,w]$ in which they occur. For $p\in\J_c(B)$
put
\begin{equation}\label{eq:class}
 I_{c,B}(p)=\cl_{\Box X}\bigl(\{[p^-,p]\}\cup\{[x,x]:x\in B\}\bigr).
\end{equation}
For fixed $c,B$, these sets are the \emph{classes}, ordered by inclusion.
Each is a closed subset of $\widehat B$, so only finitely many occur
by Lemmas~\ref{lem:finite}, \ref{lem:interval}
and~\ref{lem:square}. For $x\in B$,
\[
 x=\bigvee_x\bigl(\J_c(B)\cap\dd x\bigr).
\]
Indeed $c$ is the empty join. If $x>c$ is not join-irreducible, it
has two distinct maximal strict predecessors in the finite lattice
$[c,x]$. Their join is $x$, and induction on $|[c,x]|$ applies.

\section{Implications in finite trees}\label{sec:implications}

The class order has a useful description in terms of finite lattices.
Throughout this section use $X=\uu c$ and a finitely generated closed
set $B\subseteq\kk(X)$. Label each vertex $v$ of a finite connected
graph by $w_v\in B$ and each edge $e=uv$ by $p_e\in B$ with
$p_e\le w_u,w_v$. A \emph{section} consists of values $z_v\in[c,w_v]$
satisfying
\begin{equation}\label{eq:section}
                   z_u\wedge p_e=z_v\wedge p_e
                    \qquad (e=uv).
\end{equation}
The sections form a finite lattice in pointwise order. They contain
the top family $(w_v)$ and are closed under pointwise meets.
Their joins need not be pointwise.

Suppose the graph is a tree rooted at $u$. For $x\in[c,w_u]$ define
$S(u,x)$ recursively by
\[
 S(u,x)_u=x,\qquad S(u,x)_v=S(u,x)_t\wedge p_{tv}
 \quad(t\text{ the parent of }v).
\]
At each edge the child value is below the edge label, so
\eqref{eq:section} holds. For any section $z$, induction on the
distance from $u$ gives
\[
 S(u,x)\le z\quad\Longleftrightarrow\quad x\le z_u.
\]
Indeed $S(u,x)_t\le z_t$ implies
$S(u,x)_v\le z_t\wedge p_{tv}=z_v\wedge p_{tv}\le z_v$.
If $z\le S(u,x)$ then $z_v\le p_{tv}$ at each child, hence
$z_v=z_t\wedge p_{tv}$. Consequently
\[
 [c,x]\cong\dd S(u,x),\qquad y\longmapsto S(u,y),\qquad z\longmapsto z_u .
\]
In particular $S(u,p)$ has greatest strict predecessor $S(u,p^-)$
for $p\in\J_c(B)$ below $w_u$. Conversely every section $z$ satisfies
\[
 z=\bigvee_{u}\ \bigvee_{\substack{p\in\J_c(B)\\p\le z_u}} S(u,p).
\]
Each summand lies below $z$, and at $u$ their join dominates every
$p\le z_u$ in $\J_c(B)$, hence $z_u$. Thus every join-irreducible
section is one of these summands.

Fix a section $G$, called the background. A \emph{site} of type
$p\in\J_c(B)$ is a marked vertex with label $p$ and background $p^-$.
In any section above $G$ its value is either low ($p^-$) or high ($p$).
A collection of sites \emph{forces} a site if every section above $G$
high at the given sites is high at that site. Equivalently the least
section above $G$ making the inputs high does so. To mark $S(u,p)$
when $G_u\wedge p=p^-$ we can attach a fresh leaf of label $p$ by an
edge of label $p$ at $u$. Each old section extends uniquely by
restriction, and the new site is high exactly when the old section
dominates $S(u,p)$. We can thus use distinct terminal leaves even if
the sites to be tested are at the same vertex.

\begin{lemma}\label{lem:logic}
For $p,q\in\J_c(B)$ the inclusion $I_{c,B}(q)\subseteq I_{c,B}(p)$
holds exactly when there is a finite labelled tree with a background
in which a site of type $p$ forces one of type $q$.
\end{lemma}
\begin{proof}
Put $I=I_{c,B}(p)$. Since $I$ contains all $[x,x]$ for $x\in B$,
\[
 I_{c,B}(q)\subseteq I\quad\Longleftrightarrow\quad [q^-,q]\in I .
\]

\emph{From inclusion to an implication.}
Take a finite derivation of $[q^-,q]$ and form a rooted tree with
one vertex per occurrence of an interval. A vertex $v$ carrying
$[b_v,w_v]$ has label $w_v$ and background $b_v$. All the intervals
belong to $\widehat B$. The root is the output. If the derivation
has no inference, append the restriction of the premise to itself.
The leaves are constants or copies of $[p^-,p]$, since the empty
join $[c,c]$ is a constant. Assign the edge labels as follows.
\begin{enumerate}[label=\textup{(\roman*)}]
\item For a restriction $[b_v,w_v]\st[b_u,w_u]$ from a child $u$
to its parent $v$, take $p_{uv}=w_v$. Then $b_v=b_u\wedge w_v$.
\item For a minimal upper bound at $v$ of the intervals of its children
$u$, take $p_{uv}=w_u$. By Lemma~\ref{lem:interval},
$b_u=b_v\wedge w_u$ and $w_v=\bigvee_{w_v}\{w_u:u\text{ a child of }v\}$.
\end{enumerate}
Thus $b=(b_v)$ satisfies \eqref{eq:section}. If $z\ge b$ is high at
each nonconstant leaf, then $z_v=w_v$ at every leaf. Inductively,
in (i) $z_v=z_u\wedge w_v=w_v$, and in (ii) $z_v$ bounds all $w_u$,
so $z_v=w_v$.

For a set $A$ of nonconstant leaves let
$z(A)=b\vee\bigvee_{u\in A}S(u,p)$ in the section lattice.
Choose $A$ minimal with $z(A)$ high at the root. Since $z(\varnothing)=b$,
$A\ne\varnothing$. For $u\in A$ put $G=z(A\setminus\{u\})$.
The root is low in $G$, and $G_u=p^-$, since $G_u=p$ would imply
$G=z(A)$. As $G\vee S(u,p)=z(A)$, the site $u$ forces the root over $G$.

\emph{From an implication to inclusion.}
Let $i$ force $j$ over a background $b$, with types $p,q$ respectively.
Set $z_i=p$ and $z_v=b_v$ for $v\ne i$. For either orientation
$u\to v$ of an edge, replace only $z_v$ by
\[
 z'_v=z_v\vee_{w_v}t,\qquad t=z_u\wedge p_{uv},
 \qquad\text{whenever }t\not\le z_v .
\]
Each update strictly increases $z$ in the finite product
$\prod_v[c,w_v]$. Every section $s\ge b$ with $s_i=p$ bounds the
initial tuple. If $z\le s$, then $t\le s_u\wedge p_{uv}\le s_v$,
so $z'\le s$. At termination both inequalities along each edge hold,
hence $z$ is the least such section.

We verify the invariant $[b_v,z_v]\in I$ for all $v$. Initially
these intervals are constants or $[p^-,p]$. For an update, $b_u\le z_u$
and \eqref{eq:section} for $b$ give
\[
 b_u\wedge t=b_u\wedge p_{uv}=b_v\wedge p_{uv}=b_v\wedge t .
\]
Thus $[b_v\wedge t,t]\st[b_u,z_u]$ belongs to $I$. Its join with
$[b_v,z_v]$ inside $\dd[b_v,w_v]$ is $[b_v,z'_v]$, a minimal upper
bound by Lemma~\ref{lem:interval}. This proves the invariant.
At termination $z_j=q$ by the implication, so $[q^-,q]\in I$.
\end{proof}

Three sites give a \emph{binary implication} if the two inputs jointly
force the output and neither input alone does. Suppose the types
$p_1,p_2,q$ of these sites have the same class as $p$. By
Lemma~\ref{lem:logic} choose disjoint trees for the implications
$p\to p_1$, $p\to p_2$ and $q\to p$. Identify their respective
$p_1,p_2,q$ terminals with the corresponding original sites.
Each identification joins two trees at a single vertex, and both
background values there are the greatest strict predecessor of its
label. Hence the backgrounds define a section. If both new inputs
are high, both old inputs are high, forcing first the old output
and then the new output.

For $i=1,2$, choose an old section above the old background high at
$i$ and low at the output. Its other input is low by joint forcing.
Extend it by the top section on the $i$th input tree and by the
prescribed backgrounds on the other two trees. The values match
at each identified vertex. This proves individual insufficiency
for the two new inputs.

\paragraph{An example.}
In the diamond $M_3$ with atoms $a,b,c$, take a central vertex
labelled $1$ and three leaves with respective vertex and edge labels
$a,b,c$. A section with central value $t$ has leaf values
$(t\wedge a,t\wedge b,t\wedge c)$. Over $t=0$ we have
$c\le a\vee b=1$ and $c\not\le a$, $c\not\le b$.
Over $t=c$ the first two sites are low and $b\le c\vee a$.
Hence $a$ forces $b$ there. Permuting $a,b,c$ and applying
Lemma~\ref{lem:logic} gives
$I_{0,M_3}(a)=I_{0,M_3}(b)=I_{0,M_3}(c)$.

\section{An infinite closure forces a binary implication}\label{sec:descent}

\begin{proposition}\label{prop:descent}
If $B_0\subseteq\kk(D)$ is infinite, closed and finitely generated,
there is a finite tree labelled in $B_0$, with background and three
sites of a single type, giving a binary implication.
\end{proposition}

In the proof of Proposition~\ref{prop:descent} suppose that no such
tree exists. Write $I(p)=I_{\bot,B_0}(p)$ and let $p_*$ denote the
greatest strict predecessor of $p$ in $D$. By the replacement of
sites after Lemma~\ref{lem:logic}, the assumption excludes every
binary implication whose three types have the same original class.

Let $c\in B_0$ and let $B\subseteq B_0\cap\uu c$ be infinite, closed
and finitely generated in $\kk(\uu c)$. Thus $[c,w]\subseteq B$
for $w\in B$. The classes $I_{c,B}(j)$ are relative to this cone.
The next lemma assigns to each $j\in\J_c(B)$ an original class.

\begin{lemma}\label{lem:colour}
For $j\in\J_c(B)$ choose any minimal $x$ of $\dd j\setminus\dd j^-$
in $D$. Then $x\in\J_{\bot}(B_0)$,
\[
                x_*=x\wedge j^-,\qquad c\vee_j x=j,
\]
and $\lambda_c(j)=I(x)$ is independent of the choice. If a site of
type $j$ forces one of type $k$ in a relative tree, then
$\lambda_c(j)\supseteq\lambda_c(k)$. A relative binary implication
with all three $\lambda_c$ equal is impossible.
\end{lemma}
\begin{proof}
The ideal $\dd j$ is finite and contained in $B_0$. Since
$j\not\le j^-$, the set $\dd j\setminus\dd j^-$ is nonempty.
Let $x$ be any minimal member. Then $x\wedge j^-<x$ and
\[
 \{t\in D:t<x\}=\dd x\cap\dd j^-=\dd(x\wedge j^-)
\]
by minimality of $x$.
Thus $x\in\J_{\bot}(B_0)$ and $x_*=x\wedge j^-$.
Since $x\not\le j^-$ and every $y\in[c,j)$ lies below $j^-$,
$c\vee_j x=j^-\vee_j x=j$. In $\Box D$ we have
\[
 [x_*,x]\st[j^-,j],\qquad
 [j^-,j]\in\mub_{\Box D}\{[x_*,x],[j^-,j^-]\}.
\]
The second relation follows by taking the join inside $\dd[j^-,j]$.
Consequently $I(x)$ is the closure of $[j^-,j]$ together with
$\{[t,t]:t\in B_0\}$, independent of $x$.

For each marked vertex $v$ of relative type $j$, attach a leaf
$\ell$ of label $x$ by an edge of label $x$. In the tree over $\bot$
extend the background $G$ by $G_\ell=j^-\wedge x=x_*$.
Restriction to the old vertices is a bijection on sections above
the respective backgrounds. Indeed $z_v\ge G_v\ge c$ at every old
vertex, and the unique extension is $z_\ell=z_v\wedge x$. At a site,
\[
 z_\ell=x\ \Longleftrightarrow\ x\le z_v\
 \Longleftrightarrow\ c\vee_j x\le z_v\
 \Longleftrightarrow\ z_v=j .
\]
Thus a relative implication $j\to k$ gives
$\lambda_c(k)\subseteq\lambda_c(j)$ by Lemma~\ref{lem:logic}.
A relative binary implication with three equal values of $\lambda_c$
would give one over $\bot$ with equal original classes, contrary to
the standing assumption.
\end{proof}

By Lemmas~\ref{lem:logic} and~\ref{lem:colour}, for $j,k\in\J_c(B)$,
\[
 I_{c,B}(j)\subseteq I_{c,B}(k)
 \quad\Longrightarrow\quad \lambda_c(j)\subseteq\lambda_c(k).
\]
In particular, $\lambda_c$ is constant on each relative class.
\begin{lemma}\label{lem:topclass}
Let $\Lambda$ be maximal by inclusion among the values of $\lambda_c$
on $\J_c(B)$. Only finitely many $j\in\J_c(B)$ have
$\lambda_c(j)=\Lambda$. Some such $j$ is join-prime in every
$[c,w]$ containing it, for $w\in B$.
\end{lemma}
\begin{proof}
First we prove two facts for an arbitrary cone $\uu c$ and a
finitely generated closed $B\subseteq\kk(\uu c)$. Write
$C(j)=I_{c,B}(j)$. Neither fact requires the supposition made in
the proof of Proposition~\ref{prop:descent}.

\emph{Claim 1.} If a class $C$ has two distinct representatives,
there is a binary implication whose output has class $C$ and whose
two input classes contain $C$.

Choose $j,k$ with $C(j)=C(k)=C$ and $j\not\le k$, interchanging
the representatives if necessary. By Lemma~\ref{lem:logic} take trees
realizing $j\to k$ and $k\to j$. Identify their $k$ terminals.
The backgrounds agree at $k^-$, so over their union the first
$j$ terminal forces the last one.

Let $o$ be the meet of the edge labels on the path joining the two
$j$ terminals. Successive meets exist, since the meet so far and
the next edge label are below the intervening vertex label.
The result is the greatest common lower bound of the path labels
in either orientation. The path passes through $k$, so $c\le o\le j,k$.
Since $j\not\le k$, we have $o<j$, hence $o\le j^-$.

Join two copies of this tree by identifying the final $j$ of the
first with the initial $j$ of the second. Let $G$ be the combined
background, $v,w$ the extreme terminals and $P=S(v,j)$,
$Q=S(w,j)$ in the lattice of sections. Then $Q^-=S(w,j^-)\le G$,
$Q\not\le G$ and $Q\le G\vee P$. On the first copy propagate
$j$ from $v$ and on the second propagate $j^-$ from $w$.
At the identified vertex the values are $j\wedge o=o=j^-\wedge o$.
The resulting section dominates $P,Q^-$ but takes value $j^-$ at
$w$. Thus
\begin{equation}\label{eq:bare}
 Q\le G\vee P,\qquad Q\not\le Q^-\vee P .
\end{equation}

In the finite section lattice let
$\mathcal M=\{Z:Q^-\le Z,\ Q\not\le Z\}$.
By \eqref{eq:bare}, $G$ and $Q^-\vee P$ lie in $\mathcal M$ and
have no common upper bound there. Thus $\mathcal M$ has at least
two maximal elements. Choose distinct maximal elements
$X,Y$ of $\mathcal M$ with $H=X\wedge Y$ maximal among the meets
of all such pairs. Choose $R_1$ minimal in $\dd X\setminus\dd H$
and $R_2$ minimal in $\dd Y\setminus\dd H$. For $i=1,2$ every
strict predecessor of $R_i$ lies below $R_i\wedge H<R_i$. Thus
$R_1,R_2$ are join-irreducible and
\[
 R_i^-=R_i\wedge H\quad(i=1,2),\qquad Q^-\le H .
\]
Since $H\vee R_1\le X$ and $H\vee R_2\le Y$, we have
$Q\not\le H\vee R_i$ for $i=1,2$. We claim that
$Q\le H\vee R_1\vee R_2$. Otherwise extend $H\vee R_1\vee R_2$
to a maximal $Z\in\mathcal M$. Then $Z\ne X$, since
$R_2\le Y$ and $R_2\not\le X\wedge Y$. But
$X\wedge Z\ge H\vee R_1>H$, contrary to the choice of $X,Y$.

For each $T\in\{R_1,R_2,Q\}$ choose $T=S(t,p)$ as in
Section~\ref{sec:implications}, taking $(t,p)=(w,j)$ for $Q$.
Since $T^-\le H$ and $T\not\le H$, we have $H_t\wedge p=p^-$.
Attach a terminal leaf of type $p$ at $t$ for each $T$.
The inequalities just proved give a binary implication over $H$.
For $\{i,h\}=\{1,2\}$, the sites for $R_i,Q$ are both low over
$H\vee R_h$, since $R_i\le H\vee R_h$ would imply $Q\le H\vee R_h$.
Over this background $R_i$ forces $Q$. By Lemma~\ref{lem:logic}
both input classes contain $C(j)=C$. This proves Claim~1.

\emph{Claim 2.} If $j$ is the unique representative of a maximal
relative class, then $j$ is join-prime in every $[c,w]$ with
$j\le w\in B$.

By Lemma~\ref{lem:logic}, a type $r$ forcing $j$ satisfies
$C(j)\subseteq C(r)$, hence $r=j$. Fix $w\in B$ above $j$ and
choose $t$ maximal in $\{y\in[c,w]:j^-\le y,\ j\not\le y\}$.
This set contains $j^-$. For $x\in[c,w]$ with $x\not\le t$ choose
$r$ minimal in $[c,x]\setminus\dd t$. Then
\[
 r^-=r\wedge t,\qquad j\wedge t=j^-,\qquad j\le t\vee_w r ,
\]
where the last inequality follows from $t\vee_w r>t$ and maximality.
At a vertex labelled $w$ with background $t$, the leaves for $r,j$
therefore realize $r\to j$. Thus $r=j$ and $j\le x$. It follows that
$\{x\in[c,w]:j\not\le x\}=[c,t]$, a set closed under joins in $[c,w]$.
This proves Claim~2.

\emph{Application to $\Lambda$.}
Let $\lambda_c(j)=\Lambda$. If $C(j)$ had two representatives,
Claim~1 would give a binary implication with all three classes
containing $C(j)$. By monotonicity of the assignment to original
classes and maximality of $\Lambda$, all three original classes
would equal $\Lambda$, contrary to Lemma~\ref{lem:colour}.
Hence $j\mapsto C(j)$ is injective on $\lambda_c^{-1}(\Lambda)$.
There are finitely many relative classes by \eqref{eq:class} and
the argument following it. Choose $j$ in this fibre with $C(j)$
maximal there. If $C(j)\subseteq C(r)$ then
$\Lambda\subseteq\lambda_c(r)$, so $\lambda_c(r)=\Lambda$ and
$C(r)=C(j)$. Thus $C(j)$ is maximal among all relative classes
and has a unique representative. Claim~2 applies.
\end{proof}

\begin{lemma}\label{lem:older}
For $c\le c'$ and $B'\subseteq B$ closed relative to $c'$, every
$k\in\J_{c'}(B')$ has a representative $j\in\J_c(B)$ satisfying
\[
           j\le k,\qquad j\not\le c',\qquad
           \lambda_c(j)=\lambda_{c'}(k).
\]
\end{lemma}
\begin{proof}
Let $u$ be the greatest strict predecessor of $k$ in $[c',k]$.
Choose $j$ minimal in $[c,k]\setminus\dd u$, which contains $k$.
Since $j\wedge u\ge c$, minimality gives $j^-=j\wedge u$ in $[c,j]$.
Also $j\not\le c'$ because $c'\le u$. Choose $x$ minimal in
$\dd j\setminus\dd j^-$ in $D$. Then $x\le k$ and $x\not\le u$,
since $x\le j$ and $x\not\le j\wedge u$. Every $t<x$ satisfies
$t\le j^-\le u$. Thus $x$ is minimal in $\dd k\setminus\dd u$ as
well. Lemma~\ref{lem:colour} gives
$\lambda_c(j)=I(x)=\lambda_{c'}(k)$.
\end{proof}

\begin{proof}[Proof of Proposition~\ref{prop:descent}]
Call $(c,B)$ a stage if $c\in B\subseteq B_0$ and $B$ is an
infinite finitely generated closed set in $\kk(\uu c)$ whose proper
closed subsets are all finite. At $c=\bot$ take a minimal infinite
closed subset of $B_0$. Lemma~\ref{lem:finite} ensures its existence
and finite generation.

\emph{Raising the bottom.}
Let $(c,B)$ be any stage and let $c<j\in B$ be join-prime in each
$[c,w]$ with $j\le w\in B$. We show that there is a stage $(j,B')$
with $B'\subseteq B$. This step uses only the stage conditions and
join-primality. Put $F=B\setminus\uu j$. It is lower in $\uu c$
and contains $c$. If $x,y\in F$, $z\in\mub_D\{x,y\}$ and $j\le z$,
then $j\le x\vee_z y=z$ contradicts join-primality. Thus $F$ is
closed and proper, hence finite. The set $B^+=B\cap\uu j$ is
infinite and closed relative to $j$.

Write $B=\cl_{\uu c}(S)$ with $S$ finite. We have
\[
 B^+=\cl_{\uu j}(S^+),\qquad
 S^+=\{j\}\cup(S\cap\uu j)\cup\bigcup_{y\in F}\mub_D\{j,y\}.
\]
Indeed $S^+\subseteq B^+$ by closedness, and $S^+$ is finite by M.
For the other inclusion induct on a derivation of $z\in B$ with
$z\ge j$. The generator case follows from $S\cap\uu j\subseteq S^+$.
A downward step has its premise above $j$. For
$z\in\mub_D\{y_1,y_2\}$ put $t_i=j\vee_z y_i$. If $j\le y_i$,
$t_i=y_i$ belongs to the new closure by induction. Otherwise
$y_i\in F$ and $t_i\in S^+$. Since $y_i\le t_i\le z$, any upper
bound of $t_1,t_2$ below $z$ equals $z$. Hence
$z\in\mub_{\uu j}\{t_1,t_2\}$. By Lemma~\ref{lem:finite} a minimal
infinite closed subset $B'$ of $B^+$ gives the required stage.

\emph{Descent.}
For a stage $(c,B)$ put
$\mathcal L(c,B)=\{\lambda_c(j):j\in\J_c(B)\}$.
This set is finite and nonempty since $B$ is infinite and its
elements are local joins of irreducibles.
Choose $(c_0,B^*)$ minimizing $|\mathcal L(c_0,B^*)|$, and choose
$\Lambda$ maximal in $\mathcal L(c_0,B^*)$. By
Lemma~\ref{lem:topclass} the set
\[
 R=\{r\in\J_{c_0}(B^*):\lambda_{c_0}(r)=\Lambda\}
\]
is finite. Among stages $(c,B)$ with $c\ge c_0$ and $B\subseteq B^*$
choose one minimizing $|R\setminus\dd c|$. Lemma~\ref{lem:older}
gives $\mathcal L(c,B)\subseteq\mathcal L(c_0,B^*)$, hence equality
by the first minimum.

By Lemma~\ref{lem:topclass} some $j\in\J_c(B)$ with
$\lambda_c(j)=\Lambda$ is join-prime in every $[c,w]$ containing it.
The preceding construction gives a stage $(j,B')$ with $B'\subseteq B$.
By Lemma~\ref{lem:older} applied at $c_0,c$ there exists $r\in R$
with $r\le j$ and $r\not\le c$. Thus
\[
 R\setminus\dd j\ \subsetneq\ R\setminus\dd c ,
\]
contrary to the second minimum.
\end{proof}

\section{Transferring a finite test to arbitrary arguments}\label{sec:transfer}

We isolate the exact finite configuration required of a codomain.
Let $Y$ be a meet-cpo with bottom $0$. Suppose a principal ideal
$\dd h$ is a finite lattice consisting of compact elements of $Y$.
All joins in the following conditions are taken in this ideal.
Let $U_A,U_B,U_C$ be three atoms of $\dd h$.
For a background $K\le h$ missing all three atoms, write
\[
             i\Rightarrow_K j\quad\text{if}\quad U_j\le K\vee U_i .
\]
Here missing means $U_i\not\le K$, or equivalently $U_i\wedge K=0$.
Each background below misses all three atoms. The backgrounds may differ.
\begin{enumerate}[label=(\roman*),midpenalty=10000]
\item\label{cond:ring} There are implications along
$A\to B\to C\to A$.
\item\label{cond:and} For some $K$,
$U_C\le K\vee U_A\vee U_B$ but
$U_C\not\le K\vee U_A$ and $U_C\not\le K\vee U_B$.
\item\label{cond:strict} For some $K$ and $i,j$, we have
$i\Rightarrow_K j$ and $U_i\not\le K\vee U_j$.
\end{enumerate}

Condition~\ref{cond:and} implies that $U_A,U_B,U_C$ are distinct.
Indeed, $U_A=U_B$ would give $K\vee U_A\vee U_B=K\vee U_A$.
If $U_C=U_i$ for $i=A$ or $B$, then $U_C\le K\vee U_i$.

For compact $x\in D$ and $U\le h$ write $\step{x}{U}$ for the step
taking value $U$ on $\uu x$ and $0$ elsewhere. It is stable and
compact by Section~\ref{sec:structural}. We shall use the criterion
\begin{equation}\label{eq:step}
 \step{x}{U}\st f
 \ \Longleftrightarrow\
 \begin{cases}
 U\le f(x),\\
 U\wedge f(t)=0 &\text{for }t\text{ compatible with }x,\ t\not\ge x.
 \end{cases}
\end{equation}
For necessity, evaluate at $x$. If $x,t\le w$ and $x\not\le t$,
stable comparison gives $0=\step{x}{U}(t)=U\wedge f(t)$.
Conversely $U\le f(x)$ implies pointwise comparison. For $t\le w$
with $x\not\le w$ both sides of the restriction equation are $0$.
If $x\le w$, its right side is $U\wedge f(t)$, equal to $U$ when
$x\le t$ and to $0$ otherwise by the second condition.

For $Z=[D\arr Y]$, denote by $e_x$ the step $\step{x}{U_A}$.

\begin{lemma}\label{lem:force}
Under \ref{cond:ring}--\ref{cond:strict}, for every finite
$S\subseteq\kk(D)$ there is a finite set $\mathcal L\subseteq\kk(Z)$ such
that any $P\st\mathrm{id}_Z$ fixing $\mathcal L$ fixes $e_x$ for every
$x\in\cl_D(S)$.
\end{lemma}
\begin{proof}
Write $s_i(x)=\step{x}{U_i}$ and take
\[
 \mathcal L=\{\bar v:v\le h\}
 \cup\{s_i(x):x\in S\cup\{\bot\},\ i\in\{A,B,C\}\}.
\]
This is a finite subset of $\kk(Z)$. Fix $P\st\id_Z$ fixing
$\mathcal L$. For $s\st f$ in $Z$ we shall use
\[
 P(s)=s\wedge P(f),\qquad
 s\le_{\rm pt}P(f)\ \Longrightarrow\ P(s)=s,
\]
since $s,P(f)\st f$. If $P(f)(x)=f(x)$ then $P(f)$ and $f$
agree on $\dd x$. All joins of values below are in $\dd h$.

\emph{Change of atom.}
Suppose $P(s_i(x))=s_i(x)$ and $i\Rightarrow_K j$.
Put $f=\sigma_x^{K,K\vee U_i}$. Then $\bar K\st f$ and
$s_i(x),s_j(x)\st f$ by \eqref{eq:step}, since
$K\wedge U_i=K\wedge U_j=0$. Monotonicity gives
\[
 K\vee U_i\le P(f)(x)\le f(x)=K\vee U_i .
\]
Thus $s_j(x)\le_{\rm pt}P(f)$, so $P(s_j(x))=s_j(x)$.
By \ref{cond:ring}, the set
\[
 B=\{x\in\kk(D):P(s_i(x))=s_i(x)\text{ for every }i\}
\]
contains any compact $x$ for which one of the three steps is fixed.

\emph{Binary minimal upper bounds.}
Take $x,y\in B$, $m\in\mub_D\{x,y\}$ and $K$ as in \ref{cond:and}.
Set
\[
 L=K\vee U_A,\qquad R=K\vee U_B,\qquad N=L\wedge R,\qquad J=L\vee R .
\]
We have $U_C\not\le L$ and $U_C\not\le R$.
Also $U_A\not\le R$ and $U_B\not\le L$,
since otherwise $R=J$ or $L=J$. By atomicity,
\[
 U_A\wedge R=U_B\wedge L=U_C\wedge L=U_C\wedge R=0 .
\]
Define $f:D\to Y$ by
\[
 \begin{array}{c|cc}
 f(t)&y\not\le t&y\le t\\ \hline
 x\not\le t&N&R\\
 x\le t&L&J
 \end{array}\,.
\]
The table is monotone and preserves binary meets on $\two^2$ because
$N=L\wedge R$. The two compact threshold tests are stable, hence so
is $f$. By \eqref{eq:step}, $s_A(x),s_B(y)\st f$, and $\bar N\st f$.
Since $K\le N\le J$, monotonicity of $P$ gives
\[
 J=N\vee U_A\vee U_B\le P(f)(m)\le f(m)=J .
\]
Since $m$ is compact, $s_C(m)$ is defined. If $t$ is compatible
with $m$ and $m\not\le t$, then $x,y\le t$
would imply $x,y\le t\wedge m<m$, contrary to minimality.
Hence $f(t)\in\{N,L,R\}$, so $U_C\wedge f(t)=0$.
Now $s_C(m)\st f$ by \eqref{eq:step}, and
$U_C\le P(f)(m)$ gives $s_C(m)\le_{\rm pt}P(f)$. Thus $m\in B$.

\emph{Lower closure.}
Take $m\in B$ and $z\le m$. By I, $z$ is compact. Choose $K,i,j$
as in \ref{cond:strict} and put $L=K\vee U_j$, $J=K\vee U_i$.
Then $K\le L\le J$ and $U_i\wedge L=0$. Define
\[
 f(t)=
 \begin{cases}
 K&z\not\le t,\\
 L&z\le t,\ m\not\le t,\\
 J&m\le t .
 \end{cases}
\]
The two tests take values in the chain
$\{(0,0),(1,0),(1,1)\}$, on which the assignment to $K,L,J$
is monotone, hence stable. We have $\bar K\st f$ and
$s_i(m),s_j(z)\st f$ by \eqref{eq:step}. Therefore
\[
 J=K\vee U_i\le P(f)(m)\le J,\qquad
 P(f)(z)=P(f)(m)\wedge f(z)=f(z)\ge U_j .
\]
It follows that $s_j(z)\le_{\rm pt}P(f)$, whence $z\in B$.

Since $S\cup\{\bot\}\subseteq B$, the binary closure construction
of Section~\ref{sec:structural} gives $\cl_D(S)\subseteq B$.
\end{proof}

The next two lemmas explain why one more functional type is enough
to count all the forced arguments. For any $X$ put
$\Box X=[\two\arr X]$ as before.

\begin{lemma}\label{lem:remember}
Suppose $\Box(\es X)\triangleleft W$ via $i,r$ and $W$ is algebraic.
Fix a finite $\mathcal L\subseteq\kk(X)$. For any
$Q\st\mathrm{id}_X$ there is a compact $d\in W$ with the following
property. Write $r(d)=[R,P]$. Then
\[
    R(x)=Q(x)
    \quad\text{whenever every }P'\st\mathrm{id}_X
    \text{ fixing }\mathcal L\text{ fixes }x .
\]
\end{lemma}
\begin{proof}
Let $A=\kk_W(i([Q,\id_X]))$ and write $r(d)=[R_d,P_d]$ for $d\in A$.
By continuity and $ri=\id$,
\[
 \sup_{d\in A}[R_d,P_d]=[Q,\id_X],\qquad
 \sup_{d\in A}P_d(x)=x\quad(x\in X).
\]
For each $a\in\mathcal L$ choose $d_a\in A$ with $P_{d_a}(a)=a$
by compactness. Take $d\in A$ above all $d_a$. Then $P_d\st\id_X$
fixes $\mathcal L$. Since $[R_d,P_d]\st[Q,\id_X]$, the interval
comparison gives $R_d=P_d\wedge Q$. For every $x$ as in the statement,
$P_d(x)=x$, hence $R_d(x)=x\wedge Q(x)=Q(x)$.
\end{proof}

\begin{lemma}\label{lem:traces}
For any set $H\subseteq\kk(D)$ there is a stable
$Q_H\st\mathrm{id}_Z$ satisfying
\[
             U_A\le Q_H(e_x)(x)\quad\Longleftrightarrow\quad x\in H
                    \qquad(x\in\kk(D)).
\]
\end{lemma}
\begin{proof}
Put $a=U_A$, $E:Z\times D\to Y$, $E(f,t)=f(t)$, and
$v_x=(e_x,x)$ for $x\in\kk(D)$. Then $E(v_x)=a$, and $v_x$ is
compact since directedness combines the two compactness witnesses
for $e_x$ and $x$. If $(g,t)\le v_x$ and $a\le g(t)$, then
\[
 0<a\le g(t)\le e_x(t)\quad\Longrightarrow\quad x\le t\le x .
\]
Thus $g(x)=a$, and monotonicity gives $e_x\le_{\rm pt}g$.
Since $g\st e_x$, we have $g=e_x$. Therefore $v_x$ is minimal
in $E^{-1}(\uu a)$. In particular, for $v_x,w\le u$,
\[
 a\le E(w)\quad\Longrightarrow\quad
 a=E(v_x)\wedge E(w)=E(v_x\wedge w)
 \quad\Longrightarrow\quad v_x\le w .
\]
Taking $w=v_y$ and using minimality of $v_y$ shows that distinct
$v_x,v_y$ are incompatible.

Put $O_H=\bigcup_{x\in H}\uu v_x$ and let $F_H$ equal $a$ on $O_H$
and $0$ elsewhere. Compactness of the $v_x$ gives continuity.
For compatible $u,w\in O_H$, witnesses $v_x\le u$, $v_y\le w$
with $x,y\in H$ satisfy $x=y$. Thus $v_x\le u\wedge w$.
Since $O_H$ is upper, $F_H$ preserves compatible meets.

Since $E(v_x)=a$, $F_H\le_{\rm pt}E$. Let $u\le w$. If $w\notin O_H$, then
$F_H(u)=0=F_H(w)\wedge E(u)$. If $v_x\le w$ for $x\in H$, the
implication above gives $a\le E(u)\Longleftrightarrow u\in O_H$.
By atomicity,
\[
 F_H(u)=
 \begin{cases}a&a\le E(u),\\0&a\not\le E(u)\end{cases}
 =a\wedge E(u)=F_H(w)\wedge E(u).
\]
Hence $F_H\st E$. Currying gives $Q_H\st\id_Z$ with
$Q_H(e_x)(x)=F_H(v_x)$. Incompatibility gives
$v_x\in O_H\Longleftrightarrow x\in H$, as required.
\end{proof}

\begin{proposition}\label{prop:transfer}
Suppose $Y$ satisfies \ref{cond:ring}--\ref{cond:strict} and
$\Box(\es Z)\triangleleft W$ for some $\omega$-algebraic $W$, where
$Z=[D\arr Y]$. Every finite set of compacts of $D$ has finite closure.
\end{proposition}
\begin{proof}
Fix a finite $S\subseteq\kk(D)$, put $B=\cl_D(S)$ and choose
$\mathcal L$ as in Lemma~\ref{lem:force}. For a fixed retraction
$r:W\to\Box(\es Z)$ define
\[
 \Phi:\kk(W)\longrightarrow\mathcal P(B),\qquad
 \Phi(d)=\{x\in B: U_A\le r(d)(0)(e_x)(x)\}.
\]
For $H\subseteq B$ apply Lemma~\ref{lem:remember} to $X=Z$,
$\mathcal L$ and $Q_H$ from Lemma~\ref{lem:traces}. The resulting
$d$ satisfies $r(d)(0)(e_x)=Q_H(e_x)$ simultaneously for all $x\in B$
by Lemma~\ref{lem:force}. Hence $\Phi(d)=H$ by Lemma~\ref{lem:traces}.
Thus $2^{|B|}\le|\kk(W)|\le\aleph_0$, forcing $B$ to be finite
by Cantor's theorem.
\end{proof}

\section{Realizing a finite lattice of sections}\label{sec:graph}

We need three implications with different backgrounds in a single
lattice. This will require cycles of trees. We first give conditions
under which a lattice of sections is a whole principal ideal of a
stable function space. Throughout this section the bottom is $\bot$.

Let $\flatthree=\{\bot,+,-\}$ be the flat cpo. For a finite set $A$
of tokens and a set $E$ of conflicting pairs of distinct tokens,
order $T=\{S\subseteq A:(\forall e\in E)\ e\not\subseteq S\}$
by inclusion. The finite meet-cpo $T$ is a stable retract of
$\flatthree^{A\sqcup E}$. For $a\in A$ define $t_a(a)=+$.
For each $e=\{a,b\}\in E$ assign opposite signs to $t_a(e),t_b(e)$.
All unspecified entries of the tuples $t_a$ are $\bot$. Put
\[
 i(S)=\bigvee_{a\in S}t_a,\qquad
 r(t)=\{a\in A:t_a\le t\}.
\]
The join exists coordinatewise because $S$ contains no conflicting
pair, and $r(t)\in T$ because $t_a,t_b$ are incompatible for
$\{a,b\}\in E$. The individual coordinates give $ri(S)=S$.
Both maps are monotone. For compatible $S,S'$, each nonbottom sign
in a fixed coordinate has a unique supplying token, so
$i(S\cap S')=i(S)\wedge i(S')$. For compatible $s,t$,
$r(s\wedge t)=r(s)\cap r(t)$ by definition. Finiteness gives
Scott continuity.

\begin{lemma}\label{lem:representation}
Label a finite connected graph as in Section~\ref{sec:implications},
with compact labels. Let $\mathcal V$ be a finite family of nonempty
vertex sets, called supports, with the following properties.
\begin{enumerate}[label=(\alph*)]
\item\label{cut:helly} Every nonempty intersection of supports is
connected. Every pairwise intersecting family of supports has
nonempty intersection.
\item\label{cut:edge} For every oriented edge $u\to v$ with
$p_{uv}<w_v$, some $V\in\mathcal V$ contains $v$ and omits $u$,
and there is a section equal to the top off $V$ with value $p_{uv}$
at $v$.
\end{enumerate}
The lattice of sections is isomorphic to $\dd h$ in $[T\arr D]$
for some finite $T\triangleleft\flatthree^n$. Every member of this
ideal is compact.
\end{lemma}
\begin{proof}
Take $A=\mathcal V$ with disjoint supports in conflict.
For $F_v=\{V\in\mathcal V:v\in V\}$, condition~\ref{cut:helly} gives
\[
 T=\bigcup_v\mathcal P(F_v),\qquad
 V(S):=\{v:S\subseteq F_v\}=\bigcap_{V\in S}V
 \quad(S\in T).
\]
Here $V(\varnothing)$ is the full vertex set. Each $V(S)$ is nonempty
and connected. Let $C_V$ consist of the sections equal to the top
outside $V$. For $S\subseteq F_v$ define
\begin{equation}\label{eq:htoken}
 h_v(S)=\bigwedge^{w_v}_{\substack{V\in\mathcal V\setminus S\\z\in C_V}} z_v ,
\end{equation}
with the meet taken in $\dd w_v$ and empty meet $w_v$.
We have $h_v(F_v)=w_v$ since $v\notin V$ for $V\notin F_v$.
For $S,S'\subseteq F_v$, taking complements gives
$h_v(S\cap S')=h_v(S)\wedge h_v(S')$.

Fix an edge $uv$ and put $I=F_u\cap F_v$, $p=p_{uv}$.
For $V\notin I$ and $z\in C_V$ we have either $z_u=w_u$ or
$z_v=w_v$, so \eqref{eq:section} gives $z_v\ge p$.
Hence $h_v(I)\ge p$. If $p<w_v$, condition~\ref{cut:edge} supplies
a term $z_v=p$ with $V\notin I$. Therefore $h_v(I)=p$ in both cases,
and likewise $h_u(I)=p$. For $S\subseteq I$, each of the remaining
terms restricts to the same value at both ends, giving
\[
 h_v(S)=\bigwedge^{p}_{\substack{V\in I\setminus S\\z\in C_V}}
             (z_v\wedge p)
       =\bigwedge^{p}_{\substack{V\in I\setminus S\\z\in C_V}}
             (z_u\wedge p)=h_u(S).
\]
Connectivity of $V(S)$ makes $h(S)=h_v(S)$ independent of $v\in V(S)$.
Compatible $S,S'$ have a common upper bound contained in some $F_v$,
so the intersection identity proves meet preservation and monotonicity.
Thus $h$ is stable by finiteness of $T$.

For a section $z$ define $f_z(S)=z_v\wedge h(S)$ for $v\in V(S)$.
Along an edge $uv$ in $V(S)$ we have $h(S)\le p_{uv}$, so
\eqref{eq:section} gives $z_v\wedge h(S)=z_u\wedge h(S)$.
Hence $f_z$ is well defined. Within $\mathcal P(F_v)$,
\[
 f_z(S\cap S')=f_z(S)\wedge f_z(S'),\qquad
 S\subseteq S'\ \Longrightarrow\ f_z(S)=f_z(S')\wedge h(S).
\]
Thus $f_z\st h$. Conversely, for $f\st h$ put $z_v=f(F_v)$.
Then $z_v\wedge p_{uv}=f(F_u\cap F_v)=z_u\wedge p_{uv}$
on every edge $uv$. Hence $z$ is a section, and for $S\subseteq F_v$
we have $f(S)=f(F_v)\wedge h(S)=f_z(S)$. Since $f_z(F_v)=z_v$ and order in $\dd h$
is pointwise, the two assignments are inverse order isomorphisms.
For $v\in V(S)$ we have $f_z(S)\le w_v$, so $f_z(S)$ is compact
by I. Apply Lemma~\ref{lem:detect} with test set $T$.
\end{proof}

We now supply supports for a class of graphs assembled from trees.
Let $H$ be a finite connected simple bipartite graph with at least
one edge. At each vertex of $H$ put a labelled tree called a
\emph{piece}, and at each edge a labelled tree called a
\emph{connector}. We refer to both as cells. The trees are disjoint.
Each connector has two specified vertices, one for each end of its
edge. Join each of them to a specified vertex of the incident piece
by a \emph{matching edge}. The specified vertices of a cell are its
ports. A piece may use the same port more than once. All ports and
matching edges have label $p$, so a section is exactly a section on
each cell with equal values at matched ports.

\begin{lemma}\label{lem:graph}
Suppose all labels are compact. Assume that some $o\le p$ satisfies
the following two conditions.
\begin{enumerate}[label=(\roman*)]
\item In each cell, every section has the same meet with $o$ at
all ports.
\item Each connector has a section with prescribed end values
$x,y\le p$ whenever $x\wedge o=y\wedge o$.
\end{enumerate}
The resulting graph satisfies the conclusion of
Lemma~\ref{lem:representation}.
\end{lemma}
\begin{proof}
Form the incidence graph $J$ with one vertex per cell and one edge
per matching edge. It is obtained from $H$ by subdividing each edge
once. For a piece $P$, denote the set of adjacent connectors by $N(P)$.

\emph{Extension from a cell.}
Let $z$ be a section on a cell $C$. By (i) the value
$d=z_v\wedge o$ is independent of the port $v$ of $C$.
If $C$ is a connector, prescribe its two end values at the matched
ports of the two distinct adjacent pieces. On each such piece take
$S(v,z_v')$, where $z_v'$ is the prescribed value at its matched port
$v$. If $C$ is a piece, retain its section. On each unassigned piece
take $S(v,d)$ at any port $v$.
For this last section every port value $s$ satisfies $s\le d$
by propagation and $s\wedge o=d$ by (i), hence $s=d$.
All assigned port values have meet $d$ with $o$. For every remaining
connector, (ii) gives a section with the two required end values.
The matching equations now hold on the entire graph.

\emph{Supports for \ref{cut:edge}.}
A matching edge has label $p$ at both endpoints, so only edges
internal to cells require supports. For an oriented edge $u\to v$
in a cell $C$, delete the edge in $C$ and let $U$ be the component
of $v$. Take the top on $C\setminus U$ and propagate $p_{uv}$
from $v$ in $U$. This is a section on $C$ since the two restrictions
to the deleted edge both equal $p_{uv}$. Construct a support $V$
with $V\cap C=U$, and an extension equal to the top outside $V$,
by the following cases. We identify a cell with its vertex set.
\begin{enumerate}[label=\textup{(\arabic*)}]
\item If $U$ contains no port, take $V=U$ and the top on all other
cells. All matching values on $C$ are $p$.
\item If $U$ contains all ports, take $V=U\cup\bigcup_{C'\ne C}C'$
and use the extension just proved.
\item Otherwise a port outside $U$ has value $p$. By (i) each port
value $s$ on $C$ satisfies $s\wedge o=p\wedge o=o$, so $s\ge o$.

If $C=P$ is a piece, let $N_U$ consist of the connectors matched
to a port of $P$ in $U$. Put $V=U\cup\bigcup_{A\in N_U}A$.
On each such connector use (ii) with the prescribed near value
and far value $p$. All remaining cells take the top.

If $C$ is a connector, exactly one end is in $U$. Let $P$ be the
piece matched to that end and put
\[
 V=U\cup P\cup\bigcup_{A\in N(P)\setminus\{C\}}A .
\]
Propagate the value of this end from the matched port in $P$.
By (i) all port values of $P$ dominate $o$.
On each $A\in N(P)\setminus\{C\}$ use (ii) with far value $p$.
Take the top on every remaining cell.
\end{enumerate}
In each case $v\in V$, $u\notin V$ and the extension takes value
$p_{uv}$ at $v$. Use the finite family of all supports so obtained.

\emph{Intersections for \ref{cut:helly}.}
Put $J(V)=\{C:C\cap V\ne\varnothing\}$. By construction each
nonempty $C\cap V$ is a subtree of $C$, and if $C,C'\in J(V)$
are adjacent in $J$, both ends of their matching edge belong to $V$.
Moreover $J(V)$ is the full vertex set of $J$, a singleton, or a set
$\{P\}\cup N'$ with $N'\subseteq N(P)$.

Every nonempty intersection of sets $J(V)$ is connected in $J$.
Indeed, after discarding full sets, a singleton forces the intersection
to be a singleton. Stars with the same center intersect in a star.
Stars with distinct centers can share only their unique common
connector, by simplicity of $H$. Also, every pairwise intersecting
family of sets $J(V)$ has a common cell. Full sets impose no
restriction, and a singleton forces its unique cell to be common.
For a family of stars the distinct centers are pairwise adjacent in
$H$. Bipartiteness allows at most two centers.
For one center take that piece. For two
take the unique connector between them, which belongs to every star
by pairwise intersection.

The empty intersection of supports is the whole connected graph.
For $\varnothing\ne\mathcal U\subseteq\mathcal V$ put
$J_0=\bigcap_{V\in\mathcal U}J(V)$.
If $|J_0|\ge2$, every cell in $J_0$ is incident with a matching edge
in $J_0$ by connectedness. Both ends of every such edge lie in
$\bigcap\mathcal U$. In each cell the intersection of subtrees is
connected whenever nonempty, since it contains the path between any
two of its vertices. Thus $\bigcap\mathcal U$ is connected whenever
nonempty, including the case $|J_0|=1$.

Finally, if $\mathcal U$ is pairwise intersecting, choose $C\in J_0$.
For $V,W\in\mathcal U$ the subtrees $V\cap C,W\cap C$ intersect.
If $C$ is their only common cell this follows from $V\cap W\ne\varnothing$.
Otherwise apply the matching-edge argument to $\{V,W\}$.
Root $C$ and let $a_V$ have minimum depth in $V\cap C$. For
$t\in V\cap C$ the last common ancestor of $a_V,t$ belongs to
the path between them, hence to $V\cap C$. By minimality it is
$a_V$, so $a_V$ lies on the root-to-$t$ path. Choose $V_0$ maximizing
the depth of $a_{V_0}$. For each $W\in\mathcal U$ take
$t\in V_0\cap W\cap C$. Then $a_{V_0}$ lies on the path from
$a_W$ to $t$, hence in $W$. Thus $a_{V_0}\in\bigcap\mathcal U$.
Lemma~\ref{lem:representation} now applies.
\end{proof}

\section{Three atoms from the binary implication}\label{sec:assembly}

\begin{proposition}\label{prop:network}
Suppose there is a finite tree with compact labels in $D$ and a
binary implication on three sites of the same type. Then for some
finite $T\triangleleft\flatthree^n$ and some compact
$\beta\st h$ in $[T\arr D]$, the cone $Y=\uu\beta$ has three atoms
in $\dd h$ satisfying \ref{cond:ring}--\ref{cond:strict} of
Section~\ref{sec:transfer}.
\end{proposition}
\begin{proof}
Let $a,b$ be the inputs, $c$ the output, $G$ the background,
$p$ their common type and $u=p_*$. Thus $G_a=G_b=G_c=u$.
For every $z\ge G$,
\[
 z_a=z_b=p\ \Longrightarrow\ z_c=p .
\]
Individual insufficiency gives sections $z^a,z^b\ge G$ with
\[
 (z^a_a,z^a_b,z^a_c)=(p,u,u),\qquad
 (z^b_a,z^b_b,z^b_c)=(u,p,u).
\]
Indeed the other input must be low if the output is low.
In what follows copies contain the entire tree. A new edge between
ports of label $p$ is labelled $p$, so its two values must coincide.

\emph{Construction of the connectors.}
For $i=a,b$ let $\pi_i$ be the path from $i$ to $c$ and put
$r_i=S(i,p)_c$, $o=r_a\wedge r_b$. By the recursion for $S$,
\[
 t\le r_i\quad\Longleftrightarrow\quad
 t\le p\ \text{ and }\ t\le p_e\text{ for all }e\in\pi_i .
\]
Thus $o$ is below every edge label on both paths. Meeting
\eqref{eq:section} with $o$ along these paths gives
$z_a\wedge o=z_b\wedge o=z_c\wedge o$ for every section $z$.
Since $S(a,p)\le z^a$ and $S(b,p)\le z^b$, we have $r_a,r_b\le u$,
in particular $o\le u$.

Index two copies of the tree by $1,2$ and join $c_1$ to $b_2$.
Call the resulting tree a \emph{period}, with initial port $\ell=a_1$
and final port $r=c_2$. The sections $z^b$ on the first copy and $z^a$
on the second agree at the new edge with value $u$. Above this
background $z_{b_1}=z_{a_2}=p$, so
\[
 z_\ell=p\ \Longrightarrow\ z_{c_1}=p\
 \Longrightarrow\ z_{b_2}=p\ \Longrightarrow\ z_r=p .
\]
For $t\le p$, propagation along the period without a background gives
\[
 S(\ell,t)_r=t\wedge o=S(r,t)_\ell .
\]
Indeed, each side is the greatest element below $t$ and the labels
of $\pi_a$, the new edge and $\pi_b$. In particular every section
has the same meet with $o$ at both ends.

Join two periods in series by an edge from the final port of the
first to the initial port of the second. This connector satisfies
(i) of Lemma~\ref{lem:graph}. The two period backgrounds define its
\emph{active background} $\alpha$, with both ends $u$ and the
property that a high initial port forces a high final port.
For $x,y\le p$ with $x\wedge o=y\wedge o$ put
\[
 M(x,y)|_{\text{first period}}=S(\ell,x),\qquad
 M(x,y)|_{\text{second period}}=S(r,y).
\]
The junction values agree by the propagation formula, proving (ii).
If $s$ has end values $x,y$, then $M(x,y)\le s$ by leastness on
each period. Moreover $M$ is monotone in the pair of end values, and
\[
 s\le M(x,y)\quad\Longrightarrow\quad s=M(s_\ell,s_r),
\]
where $\ell,r$ now denote the extreme ports. This follows on the
two periods from the description of $\dd S(v,t)$ in
Section~\ref{sec:implications}.

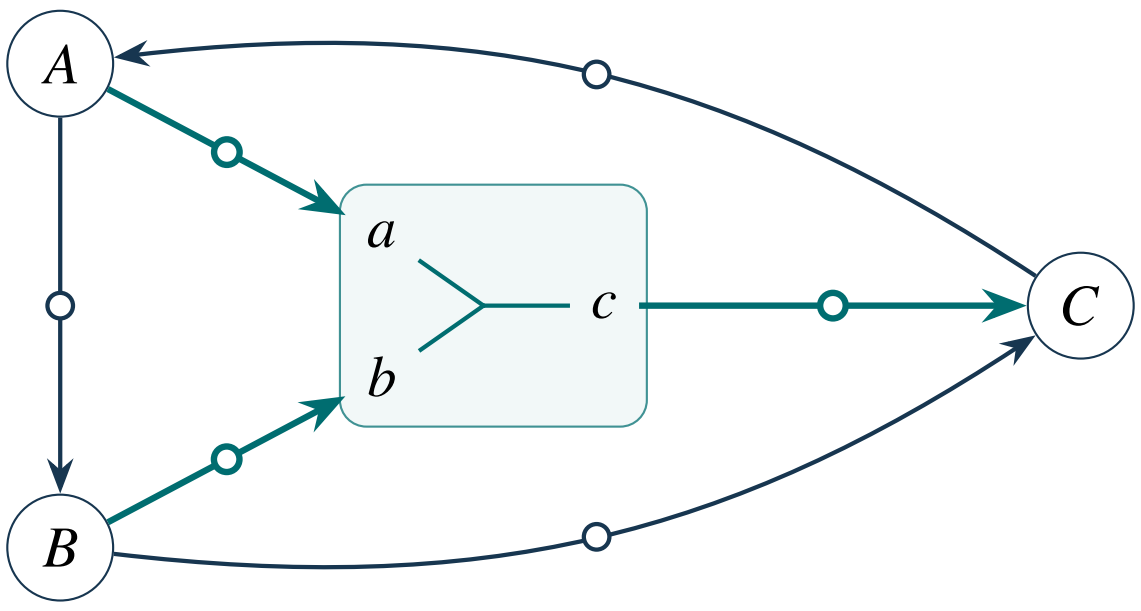
\begin{figure}[ht]
\centering
\begin{tikzpicture}[x=1cm,y=1cm,>=Stealth,
 port/.style={circle,draw=ink,fill=white,inner sep=2pt,minimum size=7mm},
 ring/.style={->,draw=ink,thick},
 arm/.style={->,draw=teal,very thick},
 rel/.style={circle,draw=ink,fill=white,inner sep=1.7pt}]
 \node[port] (A) at (-3.4,1.6) {$A$};
 \node[port] (B) at (-3.4,-1.6) {$B$};
 \node[port] (C) at (3.35,0) {$C$};
 \draw[ring] (A) -- node[rel]{} (B);
 \draw[ring] (B) to[bend right=20] node[rel]{} (C);
 \draw[ring] (C) to[bend right=20] node[rel]{} (A);
 \draw[fill=teal!5,draw=teal!75,rounded corners=5pt]
   (-1.55,-.80) rectangle (.48,.80);
 \node (a) at (-1.27,.47) {$a$};
 \node (b) at (-1.27,-.47) {$b$};
 \node (c) at (.20,0) {$c$};
 \draw[teal,thick] (a) -- (-.6,0) -- (b) (-.6,0) -- (c);
 \draw[arm] (A) -- node[rel,draw=teal]{} (a);
 \draw[arm] (B) -- node[rel,draw=teal]{} (b);
 \draw[arm] (c) -- node[rel,draw=teal]{} (C);
\end{tikzpicture}
\caption{The original tree and three external vertices.
Each arrow consists of two connectors with a one-vertex piece
(the small circle) between them. The arrow records the implication
when both connectors are active.}
\label{fig:network}
\end{figure}

\emph{The three atoms.}
Take the original tree and three singleton pieces $A,B,C$ of label
$p$. The directed links are
\[
 \mathcal R=\{A\to B,\ B\to C,\ C\to A\},\qquad
 \mathcal A=\{A\to a,\ B\to b,\ c\to C\}.
\]
Each link consists of two connectors in series with a distinct
singleton piece of label $p$ between them (the relay in
Figure~\ref{fig:network}). The graph $H$ of pieces is connected,
simple and bipartite, with the six relays on one side. The preceding
calculation verifies (i) of Lemma~\ref{lem:graph} on the original
piece and on each connector. It is automatic on singleton pieces.
By (ii) and Lemma~\ref{lem:graph}, identify the section lattice
with $\dd h$ in $[T\arr D]$ for some finite $T\triangleleft\flatthree^n$.
Every element of this ideal is compact.

For $x,y\in\{u,p\}$ define the inactive filling of a link to be
\[
 I(x,y)=(M(x,u),u,M(u,y)),
\]
listing the two connector sections and the relay value in order.
It exists since $x\wedge o=u\wedge o=y\wedge o=o$.
The active filling $(\alpha,u,\alpha)$ has endpoints $u,u$ and
dominates $I(u,u)$ by leastness of $M$. Above it a high source
forces a high relay and hence a high target. The top filling has
endpoints $p,p$.

Take $\beta$ equal to $G$ on the original piece, $u$ at $A,B,C$,
and $I(u,u)$ on every link. For $i\in\{A,B,C\}$ let $U_i$ have
the same piece values except for value $p$ at $i$, and use $I(x,y)$
with the resulting endpoints on each link. Then $\beta\le U_i$ and
\[
 z\ge\beta\quad\Longrightarrow\quad
 \bigl(U_i\le z\ \Longleftrightarrow\ z_i=p\bigr).
\]
Indeed, if $z_i=p$, its piece values dominate those of $U_i$ and
its relays are at least $u$. Leastness and monotonicity of $M$ give
the required comparison on each connector. If $\beta\le z\le U_i$
and $z_i=u$, all piece and relay values equal those of $\beta$.
The formula for sections below $M(x,y)$ then gives $z=\beta$.
Since $[u,p]=\{u,p\}$, the $U_i$ are distinct atoms of $[\beta,h]$.
For $Y=\uu\beta$ this interval is $\dd_Y h$, and its elements remain
compact since directed suprema in $Y$ are inherited.

\emph{The implications.}
For $\mathcal E\subseteq\mathcal R\cup\mathcal A$ let $K_{\mathcal E}$
be obtained from $\beta$ by using the active filling precisely on
the links in $\mathcal E$. Then $K_{\mathcal E}\ge\beta$ and
$U_i\not\le K_{\mathcal E}$ for all $i$. For $F\subseteq\{A,B,C\}$
and $j\in\{A,B,C\}$, in the finite lattice $[\beta,h]$ we have
\[
 U_j\le K_{\mathcal E}\vee\bigvee_{i\in F}U_i
 \quad\Longleftrightarrow\quad
 (\forall z\ge K_{\mathcal E})\
 \bigl[\bigl((\forall i\in F)\ z_i=p\bigr)\ \Longrightarrow\ z_j=p\bigr].
\]
For the reverse implication take $z$ equal to the join on the left.
\begin{enumerate}[label=\textup{(\roman*)}]
\item For each $i\to j\in\mathcal R$, take $\mathcal E=\{i\to j\}$.
The active filling gives $i\Rightarrow_{K_{\mathcal E}}j$.
\item Put $K=K_{\mathcal A}$. For $z\ge K$,
\[
 z_A=z_B=p\ \Longrightarrow\ z_a=z_b=p\
 \Longrightarrow\ z_c=p\ \Longrightarrow\ z_C=p .
\]
Hence $U_C\le K\vee U_A\vee U_B$. Use $z^a$ on the original tree,
$(p,u,u)$ at $(A,B,C)$, the top filling on $A\to a$, and active
fillings on $B\to b$ and $c\to C$. On $\mathcal R$ use $I(x,y)$
at the prescribed endpoints. This section lies above $K\vee U_A$
and is low at $C$, so $U_C\not\le K\vee U_A$.
For the other witness use $z^b$ and $(u,p,u)$, with the top
filling on $B\to b$ and active fillings on $A\to a$ and $c\to C$.
Again use $I(x,y)$ on $\mathcal R$. Thus $U_C\not\le K\vee U_B$.
\item If $U_i\le K\vee U_C$ for $i=A$ or $B$, then
$C\Rightarrow_K i$ is strict by (ii). Otherwise $z=K\vee U_C$
has $(z_A,z_B,z_C)=(u,u,p)$. Put
$K'=K_{\mathcal A\cup\{A\to B\}}$. Above $K'$, a high $A$ forces
$B$ and then $C$ by (ii), so $U_C\le K'\vee U_A$.
Replace the filling of $A\to B$ in $z$ by the active filling.
Both endpoints remain $u$, and the resulting section dominates
$K'\vee U_C$ while $A$ is low. Thus $U_A\not\le K'\vee U_C$.
\end{enumerate}
This verifies \ref{cond:ring}--\ref{cond:strict} in $\dd_Y h$.
\end{proof}

A subset $M$ of $D$ is \emph{cofinal} if every element of $D$
lies below some element of $M$.

\begin{lemma}\label{lem:arity}
If $D$ has no finite cofinal subset, then $D$ has arbitrarily
large finite sets of pairwise incompatible compact elements.
In particular, $D\times T\triangleleft D_1$ whenever
$T\triangleleft\flatthree^n$ with $n$ finite.
\end{lemma}
\begin{proof}
Suppose that the cardinalities of finite pairwise incompatible
subsets of $\kk(D)$ are bounded. Choose one,
$\{t_1,\ldots,t_m\}$, of maximum cardinality. We have $m\ge1$,
since $\bot$ is compact. Put $K_i=\kk(D)\cap\uu t_i$.
Two incompatible members of $K_i$ could replace $t_i$ and would
remain incompatible with every $t_j$ for $j\ne i$, contradicting
maximality of $m$. Thus each pair in $K_i$ has an upper bound
$w$ and hence an upper bound in $\kk_D(w)$ by algebraicity.
Consequently $K_i$ is directed. Write $v_i=\sup K_i$.

Each $x\in\kk(D)$ is compatible with some $t_i$, since otherwise
it could be added to the family. A compact upper bound of $x,t_i$
lies in $K_i$, so $\kk(D)\subseteq\bigcup_{i=1}^m\dd v_i$.
If $z\not\le v_i$ for every $i$, choose $x_i\in\kk_D(z)$ with
$x_i\not\le v_i$, using $z=\sup\kk_D(z)$. A common upper bound
of the $x_i$ in $\kk_D(z)$ then lies in none of the $\dd v_i$,
a contradiction. Thus $\{v_1,\ldots,v_m\}$ is cofinal, contrary
to the hypothesis.

Choose incompatible $a_+,a_-\in\kk(D)$. Define
$e:\flatthree\to D$ and $r:D\to\flatthree$ by
\[
 e(\bot)=\bot,\quad e(\pm)=a_\pm,\qquad
 r(x)=
 \begin{cases}
 +&a_+\le x,\\
 -&a_-\le x,\\
 \bot&\text{otherwise}.
 \end{cases}
\]
Since $\flatthree$ is finite and its compatible pairs are comparable,
$e$ is stable. The two thresholds for $r$ are compact and have
disjoint upper sets. Thus $r$ is continuous and on each principal
ideal at most one threshold can occur, so $r$ preserves compatible
meets. As $re=\id_{\flatthree}$, we have $\flatthree\triangleleft D$.

Now take pairwise incompatible $t_0,\ldots,t_n\in\kk(D)$.
Define $i:D^{n+1}\to D_1$ and $q:D_1\to D^{n+1}$ by
\[
 i(\mathbf x)(s)=
 \begin{cases}
 x_k&t_k\le s\quad(0\le k\le n),\\
 \bot&\text{otherwise},
 \end{cases}
 \qquad q(f)=(f(t_0),\ldots,f(t_n)).
\]
Compactness of the $t_k$ gives Scott continuity of $i(\mathbf x)$.
On each $\dd w$ at most one test can hold, so $i(\mathbf x)$
preserves compatible meets. For $\mathbf x\le\mathbf y$ and $s\le w$,
\[
 i(\mathbf x)(w)\wedge i(\mathbf y)(s)=
 \begin{cases}
 x_k\wedge y_k=x_k&t_k\le s,\\
 \bot&\text{otherwise}
 \end{cases}
 =i(\mathbf x)(s).
\]
Hence $i(\mathbf x)\st i(\mathbf y)$. For fixed $s$ the value
$i(\mathbf x)(s)$ is a coordinate projection or the constant $\bot$.
Thus $i$ preserves directed suprema and compatible meets pointwise.
Evaluation gives stability of $q$, and $qi=\id$. Taking products
and composing retractions gives
\[
 D\times T\triangleleft D\times\flatthree^n
 \triangleleft D^{n+1}\triangleleft D_1 .\qedhere
\]
\end{proof}

\begin{proof}[Proof of Theorem~\ref{thm:iter} in the first case]
Suppose $D$ has no finite cofinal subset.
Apply Proposition~\ref{prop:descent} to $B_0$ and then
Proposition~\ref{prop:network} to the resulting binary implication.
We obtain a finite $T\triangleleft\flatthree^n$ and a compact
$\beta\in[T\arr D]$ such that $Y=\uu\beta$ satisfies
\ref{cond:ring}--\ref{cond:strict}. Since $\beta$ is compact,
$Y\triangleleft[T\arr D]$. Put $Z=[D\arr Y]$.

Lemma~\ref{lem:arity} gives $D\times T\triangleleft D_1$.
Also $D\triangleleft D_1$ by constants and evaluation, and
$\Box D\triangleleft D_1$ since $\two\triangleleft D$ by
Lemma~\ref{lem:square}. Currying and exchanging arguments yield
\[
 \begin{aligned}
 Z&\triangleleft[D\arr[T\arr D]]
   \cong[D\times T\arr D]\triangleleft[D_1\arr D_1]=D_2,\\
 \Box Z&\triangleleft[\two\arr[D\times T\arr D]]
   \cong[D\times T\arr\Box D]\triangleleft[D_1\arr D_1]=D_2 .
 \end{aligned}
\]
Hence
\[
 \Box(\es Z)=[\two\arr[Z\arr Z]]
 \cong[Z\arr\Box Z]\triangleleft[D_2\arr D_2]=D_3 .
\]
Since $D_3$ is $\omega$-algebraic, Proposition~\ref{prop:transfer}
with $W=D_3$ gives $|\cl_D(S_0)|<\infty$, contradicting
$B_0=\cl_D(S_0)$. The projection argument of
Section~\ref{sec:closures} gives $D\in\SB$ in this case.
\end{proof}

\section{The case of a finite cofinal set}\label{sec:finitecover}

Suppose $M$ is a finite cofinal subset of $D$. In this case we can
work in a cone of $D$ itself. We first choose the bottom of the cone
so that the binary implication can be followed by an implication
whose output is an atom. We then show why it suffices to apply a
stable projection directly to the coordinates of a tree.

\begin{lemma}\label{lem:terminal}
There are $d\in B_0$ and an infinite finitely generated closed set
$A\subseteq B_0$ relative to $d$ such that no $j\in A$ with $j>d$
is join-prime in every $[d,w]$ with $w\in A$ and $j\le w$.
\end{lemma}
\begin{proof}
Use the stages defined in the proof of Proposition~\ref{prop:descent}.
They exist by Lemma~\ref{lem:finite}. For a stage $(c,B)$ put
$M_c=M\cap\uu c$. Choose $(c,B)$ with $M_c$ minimal under inclusion.
This is possible since $M$ is finite. Define
\[
 F=\{t\in B:(\forall m\in M_c)\ t\le m\}.
\]
For $t\in F$ the interval $[c,t]$ is closed relative to $c$.
Indeed it is lower in $\uu c$ and contains $c$. For $x,y\in[c,t]$
and $z\in\mub_D\{x,y\}$, choose $m\in M$ above $z$.
Then $c\le z\le m$, so $m\in M_c$ and $t\le m$. Hence
\[
 x,y\le z\wedge t\le z
 \quad\Longrightarrow\quad z=z\wedge t\le t
\]
by minimality of $z$. The map $t\mapsto[c,t]$ is injective on $F$.
Its values are closed subsets of $B$, so $F$ is finite by
Lemma~\ref{lem:finite}.

Consider the nonempty set
\[
 R=\{d\ge c:(\exists A\subseteq B)\ (d,A)\text{ is a stage}\}.
\]
For $d\in R$ we have $d\in B$ and $M_d\subseteq M_c$, hence
$M_d=M_c$ by minimality. Thus $R\subseteq F$. Choose $d$ maximal
in $R$ and fix a corresponding $A$. If $j\in A$ with $j>d$ were
join-prime in every $[d,w]$ containing it for $w\in A$, the
change of bottom in the proof of Proposition~\ref{prop:descent}
would give a stage $(j,A')$ with $A'\subseteq A\subseteq B$.
This would put $j>d$ in $R$, a contradiction.
\end{proof}

Put $Y=\uu d$ and denote its bottom by $0$. The set $A$ is now
closed in $\kk(Y)$. Its closure operations are precisely the
relative operations just used.

\begin{lemma}\label{lem:atomflow}
There is an atom $a\in A$ of $Y$, a binary implication with all three
sites of some type $p\in\J_d(A)$, and a second tree in which a site
of type $p$ forces a site of type $a$.
\end{lemma}
\begin{proof}
Choose $w\in A\setminus\{0\}$. The finite interval $[0,w]$ is
contained in $A$. A minimal element $a$ of $[0,w]\setminus\{0\}$
is an atom of $Y$ and satisfies $a^-=0$.
Write $C(j)=I_{d,A}(j)$. Finiteness of the classes gives a maximal
member $C$ of
\[
 \{C(j):j\in\J_d(A),\ C(a)\subseteq C(j)\}.
\]
Any class containing $C$ also contains $C(a)$, so $C$ is maximal
among all relative classes.

Apply the two claims proved in Lemma~\ref{lem:topclass} with bottom
$d$ and closed set $A$. If $C$ had a unique representative $j$,
Claim~2 would make $j$ join-prime in every $[d,w]$ containing it,
contrary to Lemma~\ref{lem:terminal}. Hence Claim~1 gives a binary
implication with output type $p$ and input types $p_1,p_2$ such that
\[
 C(a)\subseteq C(p)=C\subseteq C(p_i)\qquad(i=1,2).
\]
Maximality gives $C(p_1)=C(p_2)=C(p)$. The construction after
Lemma~\ref{lem:logic} replaces the three types by $p$. Finally,
$C(a)\subseteq C(p)$ gives a tree realizing $p\to a$ by
Lemma~\ref{lem:logic}.
\end{proof}

\begin{lemma}\label{lem:coordinates}
Let $Z=[Y\arr Y]$ and $P\st\mathrm{id}_Z$. Suppose that for a
labelled tree with background $G$ we have $f_v\in Z$ such that
$(f_v(t))_v$ is a section above $G$ for every $t$. If $P$ fixes
the constants with values $G_v$, then $(P(f_v)(t))_v$ is a section
above $G$ for every $t$.
\end{lemma}
\begin{proof}
For $f\in Z$ with $f(t)\le w$ for all $t$ and $b\le w$ define
$f_b(t)=f(t)\wedge b$ in $\dd w$. For directed $L$ and compatible
$s,t$, meet continuity and stability of $f$ give
\[
 \begin{aligned}
 f_b(\sup L)&=\bigl(\sup f(L)\bigr)\wedge b=\sup f_b(L),\\
 f_b(s\wedge t)&=f(s)\wedge f(t)\wedge b=f_b(s)\wedge f_b(t).
 \end{aligned}
\]
The map $f_b$ is monotone, and for $s\le t$,
$f_b(t)\wedge f(s)=b\wedge f(s)=f_b(s)$. Thus $f_b\st f$.
Now $P\st\id_Z$ implies $P(f_b)=P(f)\wedge f_b$ in $\dd f$.
Evaluating at $t$ gives
\[
 P(f_b)(t)=P(f)(t)\wedge f(t)\wedge b=P(f)(t)\wedge b .
\]
For an edge $uv$ of label $b$, the section equations give
$(f_u)_b=(f_v)_b$. Hence
\[
 P(f_u)(t)\wedge b=P((f_u)_b)(t)=P((f_v)_b)(t)=P(f_v)(t)\wedge b .
\]
Finally $\overline{G_v}\st f_v$ for the constant $\overline{G_v}$ of value $G_v$,
since $G_v\wedge f_v(s)=G_v$ for all $s$. Therefore
$G_v=P(\overline{G_v})(t)\le P(f_v)(t)\le f_v(t)\le w_v$, as required.
\end{proof}

Put $u=p^-$ in $Y$ and write $[b,h]_x=\sigma_x^{b,h}$ for
$x\in\kk(Y)$ and $b\le h$ in $Y$. For $P\st\id_Z$, $f=[b,h]_x$
and $w\ge x$ we have
\[
 P(f)(w)=h\quad\Longrightarrow\quad P(f)=f .
\]
Indeed $P(f)\st f$ gives $P(f)(s)=h\wedge f(s)=f(s)$ for $s\le w$,
in particular for $s=x,0$. For arbitrary $t$ take $s=x$ if $x\le t$
and $s=0$ otherwise. Then $f(t)=P(f)(s)\le P(f)(t)\le f(t)$.

\begin{lemma}\label{lem:direct}
There is a finite $\mathcal L\subseteq\kk(Z)$ such that every
$P\st\mathrm{id}_Z$ fixing $\mathcal L$ fixes $[0,a]_x$ for
all $x\in A$.
\end{lemma}
\begin{proof}
Let $G,W$ be the background and top section of the first tree in
Lemma~\ref{lem:atomflow}, and $G',W'$ those of the second tree.
Choose finite $S\subseteq A$ with $A=\cl_Y(S)$. Put $h_x=[u,p]_x$
for $x\in\kk(Y)$, and take
\[
 \mathcal L=
 \{\bar b:b\in\operatorname{im}G\cup\operatorname{im}G'\}
 \cup\{h_x:x\in S\cup\{0\}\}.
\]
All background values lie below compact labels and are compact by I.
Thus $\mathcal L$ is a finite subset of $\kk(Z)$ by
Section~\ref{sec:structural}. Fix $P\st\id_Z$ fixing $\mathcal L$ and put
\[
 B=\{x\in\kk(Y):P(h_x)=h_x\}.
\]
Then $S\cup\{0\}\subseteq B$.

Let $i,j$ be the inputs and $k$ the output of the first tree.
For $s\ge G$ write $H(s)=\{v\in\{i,j,k\}:s_v=p\}$.
The other marked entries equal $u$. Joint forcing gives
\[
 \{i,j\}\subseteq H(s)\ \Longrightarrow\ k\in H(s)
 \qquad(s\ge G).
\]
Since neither input alone forces $k$, there are $L,R\ge G$ with
$H(L)=\{i\}$ and $H(R)=\{j\}$.

\emph{Binary minimal upper bounds.}
Take $x,y\in B$ and $m\in\mub_Y\{x,y\}$. Then $m$ is compact
by Section~\ref{sec:structural}. For $t\in Y$ define the section
$f(t)=(f_v(t))_v$ by
\[
 \begin{array}{c|cccc}
 (\mathbf1_{\uu x}(t),\mathbf1_{\uu y}(t))&(0,0)&(1,0)&(0,1)&(1,1)\\ \hline
 f(t)&L\wedge R&L&R&W
 \end{array}\,.
\]
The assignment from $\two^2$ to sections is monotone and preserves
the meet of the incomparable pair. Meets of sections are pointwise,
so each $f_v$ is stable by the two compact threshold tests. We have
\[
 f_i=h_x,\qquad f_j=h_y,\qquad
 f_k(t)=
 \begin{cases}
 p&x,y\le t,\\
 u&\text{otherwise}.
 \end{cases}
\]
By Lemma~\ref{lem:coordinates}, $(P(f_v)(m))_v$ is a section above
$G$. Its entries at $i,j$ are $p$, so $P(f_k)(m)=p$.

We verify $h_m\st f_k$. Pointwise comparison follows from $x,y\le m$.
Let $s\le t$. If $m\not\le t$, then
$h_m(t)\wedge f_k(s)=u=h_m(s)$. If $m\le t$, then
\[
 x,y\le s\ \Longrightarrow\ x,y\le s\wedge m\le m
 \ \Longrightarrow\ s\wedge m=m\ \Longrightarrow\ m\le s .
\]
The converse $m\le s\Rightarrow x,y\le s$ also holds. Thus
$h_m(t)\wedge f_k(s)=p\wedge f_k(s)=h_m(s)$ in this case.
By stable restriction,
\[
 P(h_m)(m)=P(f_k)(m)\wedge h_m(m)=p .
\]
The single-value test above gives $m\in B$.

\emph{Lower closure.}
Put $K=\bigwedge\{s\ge G:k\in H(s)\}$. This family contains $W$,
and the meet is pointwise, so $k\in H(K)$.
There is a section $T\ge G$ and a site $\ell$ such that
\[
 H(T)=\{\ell\},\qquad
 \{i,j,k\}\setminus\{\ell\}\subseteq H(s)
 \ \Longrightarrow\ \ell\in H(s)\quad(s\ge G).
\]
Indeed if $i\in H(K)$, take $(T,\ell)=(L,i)$, since $k$ forces $i$
by leastness of $K$. If $j\in H(K)$, $(R,j)$ works for the same
reason. If neither holds, take $(K,k)$ and use joint forcing.

Let $z\le x\in B$. Then $z$ is compact by I. Define
\[
 f(t)=
 \begin{cases}
 G&z\not\le t,\\
 T&z\le t,\ x\not\le t,\\
 W&x\le t .
 \end{cases}
\]
The two threshold tests take values in the chain
$(0,0)<(1,0)<(1,1)$. Since $G\le T\le W$, every coordinate is
stable. At $\ell$ the map is $h_z$, and at the other two sites it
is $h_x$. By Lemma~\ref{lem:coordinates} applied at $x$, the
section $(P(f_v)(x))_v$ is above $G$ and high at those two sites.
The defining implication for $\ell$ gives $P(h_z)(x)=p$.
As $z\le x$, this yields $z\in B$.

\emph{Passage to the atom.}
We have $A=\cl_Y(S)\subseteq B$. Fix $x\in A$ and use the section
$G'$ off $\uu x$ and $W'$ on $\uu x$ in the second tree.
Each coordinate is a stable step. The input is $h_x$, and the
output is $[0,a]_x$ since $a^-=0$. By Lemma~\ref{lem:coordinates}
at $x$, the fixed input gives
$P([0,a]_x)(x)=a$. Thus $P([0,a]_x)=[0,a]_x$.
\end{proof}

\begin{proof}[Completion of the reverse implication in Theorem~\ref{thm:iter}]
Put $Z=[Y\arr Y]$. We have $Y\triangleleft D$ by compactness of $d$
and $\two\triangleleft D$ by Lemma~\ref{lem:square}. Hence
$\Box Y\triangleleft D_1$. Using $D\triangleleft D_1$ and exchanging
arguments, we obtain
\[
 \begin{aligned}
 Z&\triangleleft[D\arr D]=D_1\triangleleft D_2,\\
 \Box Z&\cong[Y\arr\Box Y]\triangleleft[D_1\arr D_1]=D_2,\\
 \Box(\es Z)&\cong[Z\arr\Box Z]\triangleleft[D_2\arr D_2]=D_3 .
 \end{aligned}
\]
Fix a retraction $r:D_3\to\Box(\es Z)$ from the last line.
For $x\in A$ put $e_x=[0,a]_x$. The proof of
Lemma~\ref{lem:traces} uses only a compact threshold in the source
and a compact atom in the target. With $Y$ in both positions and
$a$ as atom it gives, for each $H\subseteq A$, a map $Q_H\st\id_Z$
satisfying
\[
 x\in H\quad\Longleftrightarrow\quad a\le Q_H(e_x)(x)
 \qquad(x\in A).
\]
Take the finite $\mathcal L$ of Lemma~\ref{lem:direct}.
Every stable subidentity fixing $\mathcal L$ fixes all $e_x$ with
$x\in A$. Lemma~\ref{lem:remember} applied to $Q_H$ therefore gives
one $k\in\kk(D_3)$ such that $r(k)(0)(e_x)=Q_H(e_x)$ for every $x\in A$.
It follows that
\[
 \kk(D_3)\longrightarrow\mathcal P(A),\qquad
 k\longmapsto\{x\in A:a\le r(k)(0)(e_x)(x)\}
\]
is surjective. This contradicts $|\kk(D_3)|\le\aleph_0$ and
$|\mathcal P(A)|\ge2^{\aleph_0}$. Both cofinality cases exclude
an infinite finitely generated closed set. Section~\ref{sec:closures}
now gives $D\in\SB$.
\end{proof}

\section{The categorical conclusion}\label{sec:category}

We include the closure argument for $\SB$ to make both directions of
Theorem~\ref{thm:iter} explicit. This direction is classical
\cite[Proposition 12.4.4 and Exercise 12.4.5]{AC},
\cite[Theorem 2.2]{ZJ}.

\begin{lemma}\label{lem:sbarrow}
The class $\SB$ contains the singleton and is closed under products
and stable function spaces. Every member of $\SB$ has I.
\end{lemma}
\begin{proof}
Let $\mathcal P_X$ denote all finite-image stable projections on $X$.
We first show that $X\in\SB$ if and only if some countable directed
$\mathcal F\subseteq\mathcal P_X$ satisfies $\sup\mathcal F=\id_X$.
Every $p\in\mathcal P_X$ has compact values by the finite-image
argument of Section~\ref{sec:closures}. Moreover
\[
 p(x)=\max(p(X)\cap\dd x),
\]
since $p(t)\le x$ implies $p(t)=p^2(t)\le p(x)$.
Thus $p\mapsto p(X)$ is injective. If $X\in\SB$, the finite
subsets of $\kk(X)$ form a countable set, so we may take
$\mathcal F=\mathcal P_X$.

Conversely, given $\mathcal F$ as above,
$x=\sup_{p\in\mathcal F}p(x)$ is a directed supremum of compacts.
Each compact $a\le x$ lies below some $p(x)$, so these values are
cofinal in $\kk_X(x)$. Taking $x=a$ gives
\[
 \kk(X)=\bigcup_{p\in\mathcal F}p(X),\qquad
 p(a)=a\ \Longrightarrow\ \dd a\subseteq p(X).
\]
Thus $X$ is $\omega$-algebraic and has I. For $q\in\mathcal P_X$,
directedness gives a single $p\in\mathcal F$ fixing all of $q(X)$.
Then $q(x)=p(q(x))\le p(x)$ for all $x$, so $q\st p$.
Therefore $\mathcal P_X$ is directed with supremum $\id_X$.

For $X,Y\in\SB$ and $(p,q)\in\mathcal P_X\times\mathcal P_Y$, put
\[
 A_{p,q}(x,y)=(p(x),q(y)),\qquad B_{p,q}(f)=q\circ f\circ p.
\]
The assignments $(p,q)\mapsto A_{p,q}$ and $(p,q)\mapsto B_{p,q}$ extend to stable
maps on $\es X\times\es Y$ by evaluation, pairing and currying.
At $(\id_X,\id_Y)$ their values are the respective identities.
Thus the two families consist of stable projections, are countable
and directed, and have suprema the identities by continuity.
The image of $A_{p,q}$ is $p(X)\times q(Y)$, and $B_{p,q}(f)$
is determined by the function $(q\circ f)|_{p(X)}:p(X)\to q(Y)$.
In particular $|\operatorname{im}B_{p,q}|\le |q(Y)|^{|p(X)|}$.
The criterion gives $X\times Y,[X\arr Y]\in\SB$.
For the singleton the identity alone suffices.
\end{proof}

\begin{proof}[Proof of the forward implication in Theorem~\ref{thm:iter}]
Suppose $D_0=D\in\SB$. By Lemma~\ref{lem:sbarrow},
$D_i\in\SB$ implies $D_{i+1}=[D_i\arr D_i]\in\SB$.
Induction gives $D_3\in\SB$, hence $D_3$ is $\omega$-algebraic.
\end{proof}

Under the least-input convention, a Scott-continuous $f:X\to Y$ is
stable if, for each $v\le f(x)$, the set
\[
 L_f(x,v)=\{t\le x:v\le f(t)\}
\]
has a least element. Such a map preserves compatible meets.
Indeed, for $s,t\le x$ put $v=f(s)\wedge f(t)$ and
$a=\min L_f(x,v)$. Then $a\le s,t$, so
$v\le f(a)\le f(s\wedge t)\le v$.

\begin{proof}[Proof of Theorem~\ref{thm:ccc}]
Let $\mathcal C$ be a cartesian closed full subcategory under either
convention. Containment is immediate if every object is a singleton.
Otherwise fix a nonsingleton $V\in\mathcal C$ and, by algebraicity,
$d\in\kk(V)\setminus\{\bot\}$.

\emph{Products and points.}
Let $1$ be terminal in $\mathcal C$. Every constant $1\to1$ is a
morphism by fullness and has to equal $\id_1$. Hence $1$ is a
singleton, and $\mathcal C(1,X)$ identifies with the underlying set
of $X$. For any chosen product $P$ of $X,Y$, its projections induce
a monotone bijection $P\to X\times Y$ by the universal property at $1$.
For $x_0\le x_1$ and $y_0\le y_1$ take the two maps
$\sigma_d^{x_0,x_1}:V\to X$ and $\sigma_d^{y_0,y_1}:V\to Y$.
They have least inputs $\bot$ for requests below the lower value
and $d$ for every other attainable request. Their pairing $V\to P$
is monotone, and evaluating at $\bot\le d$ shows that the inverse
bijection is monotone. Thus $P$ has the coordinatewise order.

For a chosen exponential $E$ of $Y$ by $X$, the bijections
$\mathcal C(1,E)\cong\mathcal C(1\times X,Y)\cong\mathcal C(X,Y)$
identify its points with morphisms $X\to Y$. Write $\preceq$ for
the transported order. If $f\preceq g$, then $f\le_{\rm pt}g$
by monotonicity of evaluation. For $x\le y$, the points $(f,y)$
and $(g,x)$ are below $(g,y)$, so
\[
 f(x)=\operatorname{ev}\bigl((f,y)\wedge(g,x)\bigr)
     =f(y)\wedge g(x).
\]
Hence $f\preceq g$ implies $f\st g$ under either convention.

\emph{Descending chains under the least-input convention.}
Assume this convention for the moment. For $u,v\le w$ in an object
$X$, apply the least-input property of the diagonal $\Delta_X$
to $(u,v)\le\Delta_X(w)$. It gives
\[
 u\vee_w v=\min\{t\le w:u,v\le t\}.
\]
Thus $\dd w$ has all joins, since for $A\subseteq\dd w$ the joins
of finite subsets of $A$, including $\bot$ for the empty subset,
form a directed set with supremum $\bigvee_w A$.
In particular $\dd w$ is a complete lattice.

Suppose $d_0>d_1>\cdots$ in $\kk(X)$ and put
$s=\bigwedge_{n\ge0}d_n$ in $\dd d_0$. For each $H\subseteq\mathbb N$
with $0\in H$ define
\[
 f_H(x)=\max\bigl(\{s\}\cup\{d_n:n\in H,\ d_n\le x\}\bigr).
\]
The maximum exists since every nonempty set of indices has a least
member. This map is monotone. For directed $A$, if $f_H(\sup A)=d_n$
then $d_n\le x$ for some $x\in A$ by compactness, so $f_H(x)=d_n$.
If $f_H(\sup A)=s$ then $f_H(A)=\{s\}$. This proves continuity.

Fix $v\le f_H(x)$. If $v\le s$ then $\min L_{f_H}(x,v)=\bot$.
Otherwise $I=\{n\in H:v\le d_n\}$ is nonempty and finite.
Indeed, if $I$ were unbounded then $v\le d_n$ for every $n$,
whence $v\le s$. For $m=\max I$, every $t\in X$ satisfies
\[
 v\le f_H(t)\quad\Longleftrightarrow\quad d_m\le t.
\]
For necessity $f_H(t)=d_n$ with $n\in I$, so $d_m\le d_n\le t$.
Sufficiency follows from $m\in H$. Thus $d_m\le x$ is the least
input, and $f_H$ is a morphism.

In the exponential of $X$ by itself, $f_H$ is the directed supremum
of its compact approximants. Evaluation at $d_0$ is continuous and
$f_H(d_0)=d_0$ is compact. Hence some compact $g\preceq f_H$
satisfies $g(d_0)=d_0$. Since $g\st f_H$, for $x\le d_0$ we obtain
\[
 g(x)=g(d_0)\wedge f_H(x)=f_H(x).
\]
But $f_H(d_n)=d_n$ if and only if $n\in H$, since $s\le d_{n+1}<d_n$.
This requires uncountably many compact points of the exponential,
a contradiction.

\emph{Least inputs for conditionally multiplicative maps.}
Let $X,Y$ be algebraic meet-cpos with no infinite strictly decreasing
sequence in $\kk(X)$. For a Scott-continuous conditionally
multiplicative $f:X\to Y$, fix $v\le f(x)$. For each $b\in\kk_Y(v)$,
the set
\[
 A_b=\{a\in\kk_X(x):b\le f(a)\}
\]
is nonempty by $f(x)=\sup_{a\in\kk_X(x)} f(a)$ and compactness of $b$.
Choose a minimal member $a_b$ by the descending chain condition.
If $t\le x$ and $b\le f(t)$, then
$b\le f(t)\wedge f(a_b)=f(t\wedge a_b)$.
Approximating $t\wedge a_b$ gives $a\in A_b$ with $a\le t\wedge a_b$.
Thus $a=a_b$ by minimality, so $a_b\le t$.
It follows that $a_b=\min L_f(x,b)$ and $b\le b'$ implies
$a_b\le a_{b'}$. Consequently
\[
 a=\sup_{b\in\kk_Y(v)}a_b\le x,\qquad
 v=\sup_{b\in\kk_Y(v)}b\le f(a).
\]
Every $t\in L_f(x,v)$ bounds all $a_b$, so $a=\min L_f(x,v)$.
This proves the required implication of~\cite[Proposition 12.2.3]{AC}.

\emph{The exponential order.}
It follows that under either convention all conditionally
multiplicative Scott-continuous maps between objects of $\mathcal C$
are morphisms. Let $f\st g:X\to Y$. Define
\[
 F:V\times X\to Y,\qquad
 F(t,x)=\begin{cases}g(x)&d\le t,\\ f(x)&d\not\le t.\end{cases}
\]
The map is monotone since $f\le_{\rm pt}g$. For a directed subset of
$V\times X$, either its first projection misses $\uu d$ and so does
its supremum, or the pairs with first coordinate in $\uu d$ are
cofinal. Continuity follows from that of $f,g$. For compatible
arguments on the same side of the threshold, meet preservation
reduces to that of $f$ or $g$. In the mixed case, for $x,y\le w$,
\[
 f(x)\wedge g(y)=f(w)\wedge g(x)\wedge g(y)
                =f(w)\wedge g(x\wedge y)=f(x\wedge y).
\]
Thus $F$ is a morphism. Its transpose $\widehat F:V\to E$ is monotone,
so $f=\widehat F(\bot)\preceq\widehat F(d)=g$. Together with the
first implication this proves $f\preceq g\Longleftrightarrow f\st g$.

For $X\in\mathcal C$ put $E_0=X$ and choose $E_{i+1}$ to be the
exponential of $E_i$ by itself in $\mathcal C$. We have
$E_{i+1}\cong\es{E_i}$ as ordered sets. Order isomorphisms preserve
directed joins and compatible meets, and conjugation by such an
isomorphism preserves the stable order in both directions.
Thus $E_i\cong X_i$ inductively, where $X_0=X$ and $X_{i+1}=\es{X_i}$.
In particular $X_3$ is $\omega$-algebraic, so
Theorem~\ref{thm:iter} gives $X\in\SB$.

Finally Lemma~\ref{lem:sbarrow} gives the terminal object, products
and exponentials of $\SB$ under conditional multiplicativity.
Property I excludes infinite descending chains of compacts in every
object of $\SB$, so the least-input argument above identifies its
morphisms under both conventions. Thus $\SB$ itself is cartesian
closed and contains every such full subcategory.
\end{proof}

The equivalence in Theorem~\ref{thm:iter} uses conditionally
multiplicative maps at each iteration. The full subcategory
assumption in Theorem~\ref{thm:ccc} made it possible to prove
agreement of the two conventions on the objects in question.

\section{One iteration is insufficient}\label{sec:one}

We prove Theorem~\ref{thm:single}. The example uses the two
operations in $\mi$ in a particularly simple way. Each line is
generated by two of its points and introduces a third one.
The uniqueness of the line through two given points will also
control the number of compact stable endomaps.

\paragraph{The order.}
Take a bottom $\bot$, two points $a,b$, moving points $x_n$ and maximal
elements $L_n$ for $n\ge0$. Each point covers $\bot$. Call $L_n$ a
line and prescribe exactly three points below it,
\[
       L_n\text{ covers }d_n,\ x_n,\ x_{n+1},
       \qquad d_{2k}=a,\qquad d_{2k+1}=b .
\]
The diagram records incidence. Points with repeated names are identified.
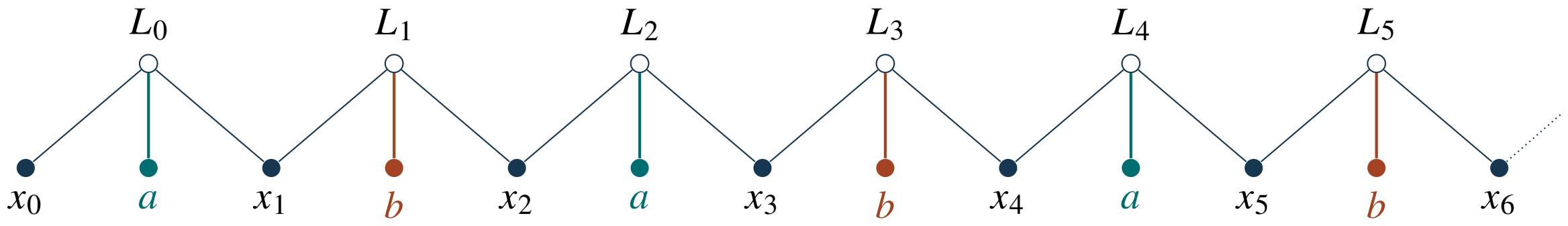
\begin{center}
\begin{tikzpicture}[x=2.42cm,y=1cm,
  point/.style={circle,fill=ink,inner sep=1.8pt},
  linept/.style={circle,draw=ink,fill=white,minimum size=5pt,inner sep=0pt}]
\foreach \j in {0,...,6}
  \node[point,label=below:$x_{\j}$] (X\j) at (\j,0) {};
\foreach \j in {0,...,5}{
  \pgfmathtruncatemacro{\k}{\j+1}
  \ifodd\j\def\anchorname{b}\def\shade{rust}\else\def\anchorname{a}\def\shade{sea}\fi
  \node[point,fill=\shade,label={[text=\shade]below:$\anchorname$}] (P\j) at (\j+.5,0) {};
  \node[linept,label=above:$L_{\j}$] (L\j) at (\j+.5,1.03) {};
  \draw[ink] (X\j)--(L\j)--(X\k);
  \draw[\shade,thick] (P\j)--(L\j);}
\draw[ink,densely dotted] (X6)--++(.26,.55);
\end{tikzpicture}
\end{center}
Write $P_n=\{d_n,x_n,x_{n+1}\}$. For $m<n$,
\[
 P_m\cap P_n=
 \begin{cases}
 \{x_n\}&n=m+1,\\
 \{d_m\}&n\ge m+2,\ n\equiv m\pmod 2,\\
 \varnothing&n\ge m+2,\ n\not\equiv m\pmod 2 .
 \end{cases}
\]
Thus each pair of distinct points lies on at most one line.
Compare~\cite[Example 12.4.13]{AC}, where a pair may occur on two lines.

The poset is countable of height two. In any directed set choose an
element of maximal height. Directedness makes it the greatest member.
Hence directed suprema are attained and every element is compact.
The only incomparable compatible pairs are distinct points of some
$P_n$. Their meet is $\bot$ and their unique upper bound is $L_n$.
This proves existence of compatible meets, and attainment of directed
suprema gives meet continuity. A bounded set containing an incomparable
pair has the unique upper bound of that pair as its join. A nonempty
chain has a greatest member, and $\bigvee\varnothing=\bot$.
Thus $D$ is bounded-complete. The principal ideals have cardinalities
$1,2,5$, with $\dd L_n=\{\bot,L_n\}\cup P_n$.

\paragraph{Failure of finite closure.}
Let $B=\cl_D(\{a,b,x_0\})$. For each $n$, $d_n\in B$ and
$\mub_D\{d_n,x_n\}=\{L_n\}$. Thus
\[
 x_n\in B\quad\Longrightarrow\quad L_n\in B
 \quad\Longrightarrow\quad x_{n+1}\in B .
\]
Induction gives $B=D$, so $\mi$ fails.

\paragraph{Stable maps on this order.}
If $f:D\to D$ is conditionally multiplicative and Scott-continuous,
then for $y\le f(x)$ the nonempty finite set $L_f(x,y)$ satisfies
\[
 y\le\bigwedge_{t\in L_f(x,y)} f(t)
   =f\left(\bigwedge L_f(x,y)\right).
\]
Hence $\bigwedge L_f(x,y)=\min L_f(x,y)$. The converse follows from
Section~\ref{sec:category}. Thus $D_1$ is the same ordered set under
both conventions.

Fix $f\in D_1$ and put $c=f(\bot)$. For $s,t\in P_m$ with $s\ne t$,
\[
 f(s),f(t)\le f(L_m),\qquad f(s)\wedge f(t)=c .
\]
If both values differ from $c$, neither can lie below the other.
They are therefore distinct points on a unique line, which must
equal $f(L_m)$, and $c=\bot$. Call $m$ \emph{active} for $f$ if
$f(d_m)\ne c$ and $f(x_m)\ne c$. For $n\ge0$ define
\begin{align*}
 f\text{ is rigid from }n
 &\ \Longleftrightarrow\ (\forall m\ge n)\ m\text{ is active for }f,\\
 f\text{ is flat after }n
 &\ \Longleftrightarrow\ (\forall m>n)\
 \bigl(f(x_m)=c\ \text{ and }\ f(L_m)=f(d_m)\bigr).
\end{align*}
In both cases put
\[
 S_n=\{\bot,a,b,x_0,\ldots,x_n,L_0,\ldots,L_n\}.
\]
\begin{lemma}\label{lem:tails}
Maps satisfying either condition are compact. For fixed $n$, within
each of the two families the values on $S_n$ determine the entire map.
\end{lemma}
\begin{proof}
First suppose $f$ is flat after $n$. Define $\rho_n:D\to S_n$ to
fix $S_n$ and send $x_m$ to $\bot$ and $L_m$ to $d_m$ for $m>n$.
Then $\rho_n(t)\le t$ and $f(t)=f(\rho_n(t))$ for all $t$.
This proves uniqueness within the flat family. If $g\st f$ and
$g|_{S_n}=f|_{S_n}$, then
\[
 f(t)=f(\rho_n(t))=g(\rho_n(t))\le g(t)\le f(t),
\]
so $g=f$.

Suppose $f$ is rigid from $n$, and again let $g\st f$ agree on $S_n$.
For $m\ge n$ assume $g(x_m)=f(x_m)$. Since $g(d_m)=f(d_m)$, the
value $g(L_m)$ bounds the distinct points $f(x_m),f(d_m)$.
Uniqueness of their common line gives $g(L_m)=f(L_m)$, whence
\[
 g(x_{m+1})=g(L_m)\wedge f(x_{m+1})=f(x_{m+1}).
\]
Induction from $m=n$ gives $g=f$. In both cases compactness follows
from Lemma~\ref{lem:detect}, since every value on $S_n$ is compact.

For uniqueness in the rigid family, let $g$ also be rigid from $n$
and agree on $S_n$, without assuming $g\st f$. The same two points
determine $g(L_m)=f(L_m)=L_k$ at the induction step.
Activity at $m+1$ implies $f(x_{m+1}),g(x_{m+1})\ne c$.
Each of these values meets both $f(d_m)$ and $f(x_m)$ at $c=\bot$.
In $\dd L_k$ the only such nonbottom element is the unique member of
$P_k\setminus\{f(d_m),f(x_m)\}$. Thus $f(x_{m+1})=g(x_{m+1})$,
and induction again gives equality.
\end{proof}

\begin{lemma}\label{lem:cuts}
If $n$ is inactive, there is a stable map $g_n\st f$ flat after $n$
that agrees with $f$ on the anchors, $\bot$, all $x_i$ with $i\le n$
and all $L_i$ with $i<n$.
\end{lemma}
\begin{proof}
For $j\ge n$ choose the incident point
\[
 t_j=\begin{cases}
 x_n&j=n\text{ and }f(x_n)\ne c,\\
 d_j&\text{otherwise}.
 \end{cases}
\]
Set $g_n(\bot)=c$, $g_n(a)=f(a)$, $g_n(b)=f(b)$ and
\[
 g_n(x_j)=
 \begin{cases} f(x_j)&j\le n,\\ c&j>n,\end{cases}
 \qquad
 g_n(L_j)=
 \begin{cases} f(L_j)&j<n,\\ f(t_j)&j\ge n.\end{cases}
\]
Then $c\le g_n(v)\le f(v)$ for all $v$. If $j=n$ and $t_n=x_n$,
inactivity gives $f(d_n)=c$. If $t_n=d_n$, then $f(x_n)=c$.
Hence for every $j\ge n$ we have $g_n(t_j)=f(t_j)$ and
$g_n(u)=c$ for $u\in P_j\setminus\{t_j\}$. Thus for $u\in P_j$,
\[
 g_n(L_j)\wedge f(u)=f(t_j)\wedge f(u)
 =\begin{cases} f(t_j)&u=t_j,\\c&u\ne t_j\end{cases}
 =g_n(u).
\]
For $j<n$ the whole ideal $\dd L_j$ is unchanged. Restriction to
$\bot$ holds since $c\le g_n(v)$ for every $v$. These are all strict
comparisons in $D$, so
$g_n(s)=g_n(w)\wedge f(s)$ whenever $s\le w$.
This implies monotonicity, and for $s,t\le w$ gives
\[
 g_n(s)\wedge g_n(t)=g_n(w)\wedge f(s)\wedge f(t)
 =g_n(w)\wedge f(s\wedge t)=g_n(s\wedge t).
\]
Since directed joins in $D$ are attained, $g_n$ is Scott-continuous.
Thus $g_n\st f$, and the formulas for $j>n$ give flatness after $n$.
\end{proof}

\begin{proposition}\label{prop:basis}
The compact elements of $\es D$ are precisely the maps rigid from
some $n$ or flat after some $n$. They form a countable basis.
\end{proposition}
\begin{proof}
Let $R_n$ and $F_n$ be the families of maps rigid from $n$ and flat
after $n$, respectively, and put $E=\bigcup_{n\ge0}(R_n\cup F_n)$.
Lemma~\ref{lem:tails} gives $E\subseteq\kk(D_1)$. For each $n$,
restriction to $S_n$ is injective on $R_n$ and separately on $F_n$.
Since $S_n$ is finite and $D$ countable, $D^{S_n}$ is countable.
Hence $E$ is countable.

For $f\in D_1$ put $E_f=E\cap\dd f$. For every $n$ there exists
$g\in E_f$ with $g|_{S_n}=f|_{S_n}$. Indeed take $g=f$ if
$f\in\bigcup_m R_m$. Otherwise there is an inactive $m>n$.
The cut $g_m$ of Lemma~\ref{lem:cuts} belongs to $F_m$ and agrees
with $f$ on $S_n$ since every line index in $S_n$ is strictly below $m$.

To prove directedness, take $h_i\in E_f\cap(R_{n_i}\cup F_{n_i})$
for $i=1,2$. Choose $g\in E_f$ agreeing with $f$ on
$S_{\max(n_1,n_2)}$. For $t\in S_{n_i}$,
\[
 (h_i\wedge g)(t)=h_i(t)\wedge f(t)=h_i(t).
\]
Since $h_i\wedge g\st h_i$, the first two cases of the proof of
Lemma~\ref{lem:tails} give $h_i\wedge g=h_i$, that is, $h_i\st g$.
Thus $E_f$ is nonempty and directed. As $\bigcup_n S_n=D$,
the approximation on $S_n$ gives $(\sup E_f)(t)=f(t)$ for each $t$.
If $f$ is compact, $f=\sup E_f$ implies $f\in E_f$.
Consequently $E=\kk(D_1)$ is a countable basis.
\end{proof}

\paragraph{The identity.}
For $e=\id_D$, we have $e(d_m),e(x_m)\ne e(\bot)$ for every $m$.
Hence $e\in R_0\subseteq\kk(D_1)$. If $D$ were stably bifinite,
$e=\sup\mathcal P_D$ for the directed family of finite-image stable
projections. Compactness gives $e\st p\st e$ for some $p\in\mathcal P_D$,
which would imply $D=p(D)$ finite. This contradiction and
Proposition~\ref{prop:basis} establish parts (i) and (ii) of
Theorem~\ref{thm:single}.

\paragraph{The second function space.}
We shall use the compact element $e$ as both the threshold and the
upper value of a step on $D_1$. The lower value may be any element
of $\dd e$.
\begin{lemma}\label{lem:twovalues}
Let $k$ be compact in a pointed meet-cpo $X$, and $u\le v$ in a
meet-cpo $Y$ with $v$ compact. The map
\[
            F(t)=\begin{cases}
                    v&k\le t,\\
                    u&k\not\le t
                 \end{cases}
\]
is compact in stable order. This holds even when $u$ is noncompact,
and holds under both conventions.
\end{lemma}
\begin{proof}
The compact threshold test gives Scott continuity and preservation
of compatible meets. For $y\le F(x)$,
\[
 \min L_F(x,y)=
 \begin{cases}
 \bot&y\le u,\\
 k&y\not\le u .
 \end{cases}
\]
Indeed in the second case $y\le F(t)$ if and only if $k\le t$. Thus $F$ has
least inputs. Suppose $G\st F$ and $G(k)=F(k)=v$. Restricting from
$k$ gives $G(\bot)=v\wedge F(\bot)=F(\bot)$. For each $t$,
\[
 \begin{aligned}
 k\le t&\ \Longrightarrow\ v=G(k)\le G(t)\le F(t)=v,\\
 k\not\le t&\ \Longrightarrow\ u=G(\bot)\le G(t)\le F(t)=u .
 \end{aligned}
\]
The second case uses $k\ne\bot$. Thus $G=F$ and
Lemma~\ref{lem:detect} applies with the single test $k$.

Let $M$ be the subposet of $[X\arr Y]$ consisting of the maps with
least inputs. If $g\st h\in M$ and $y\le g(x)$, then for $t\le x$,
\[
 y\le g(t)\ \Longleftrightarrow\ y\le g(x)\wedge h(t)
 \ \Longleftrightarrow\ y\le h(t).
\]
Hence $L_g(x,y)=L_h(x,y)$ and $g\in M$. For any directed
$\mathcal F\subseteq M$ with supremum $h$ in $M$, its supremum
$g$ in $[X\arr Y]$ satisfies $g\st h$. Lower closure gives $g\in M$,
whence $h\st g$ by leastness. Thus the two suprema agree, and
compactness of $F$ in $[X\arr Y]$ implies compactness in $M$.
\end{proof}

\newpage
\begin{proposition}\label{prop:second}
There are at least $2^{\aleph_0}$ compact stable endomaps of $\es D$
under either convention.
\end{proposition}
\begin{proof}
First let $\mathcal F$ be a directed family of endomaps of $D_1$
with least inputs, and let $g=\sup\mathcal F$ in $[D_1\arr D_1]$.
For $y\le g(x)$ and $b\in\kk_{D_1}(y)$ choose $f_b\in\mathcal F$
with $b\le f_b(x)$. Since $f_b\st g$, for $t\le x$,
\[
 b\le g(t)\ \Longleftrightarrow\ b\le f_b(x)\wedge g(t)
 \ \Longleftrightarrow\ b\le f_b(t).
\]
Thus $a_b=\min L_{f_b}(x,b)=\min L_g(x,b)$.
The $a_b$ are monotone in $b$. By Proposition~\ref{prop:basis},
$\kk_{D_1}(y)$ is directed with supremum $y$, so
$L_g(x,y)=\bigcap_{b\in\kk_{D_1}(y)}L_g(x,b)$ has least element
$\sup_b a_b$. Thus directed suprema in the least-input space exist
and agree with those in $[D_1\arr D_1]$.

For $H\subseteq\mathbb N$ put $A_H=\{x_{2i}:i\in H\}$. Each $P_j$
contains at most one member of $A_H$, since its moving points have
consecutive indices. For $t\in D$ define
\[
 q_H(t)=\max\bigl((A_H\cap\dd t)\cup\{\bot\}\bigr).
\]
The maximum exists by the preceding observation. For $s\le t$,
$q_H(s)\le q_H(t)\wedge s$. Conversely $q_H(t)\wedge s$ is either
$\bot$ or a member of $A_H$ below $s$, so
$q_H(s)=q_H(t)\wedge s$. It follows that $q_H$ is monotone and
$q_H(s)\wedge q_H(t)=q_H(w)\wedge(s\wedge t)=q_H(s\wedge t)$
for $s,t\le w$. Directed suprema are attained in $D$.
Thus $q_H\in D_1$ and $q_H\st e$.

Apply Lemma~\ref{lem:twovalues} to $X=Y=D_1$, $k=v=e$ and $u=q_H$.
Since $e\in\kk(D_1)$, the map
\[
 F_H(g)=
 \begin{cases}e&e\st g,\\ q_H&\text{otherwise}\end{cases}
\]
is compact under both conventions. As $e\ne\bot_{D_1}$,
\[
 i\in H\quad\Longleftrightarrow\quad
 F_H(\bot_{D_1})(x_{2i})=q_H(x_{2i})=x_{2i}.
\]
Thus $H\mapsto F_H$ is an injection from $\mathcal P(\mathbb N)$
into the compact elements of either second function space.
\end{proof}

This proves Theorem~\ref{thm:single}. The example fits the necessary
conditions from Section~\ref{sec:structural}. The line through a pair
of distinct points, when it exists, is unique, and compact principal
ideals are finite. The obstruction appears when the first function
space itself becomes an argument. Theorems~\ref{thm:iter} and
\ref{thm:single} leave a single case undecided for conditionally
multiplicative maps. Does $\omega$-algebraicity of $D_2$ already
imply $D\in\SB$?

\section*{Acknowledgments}
This work was completed by ChatGPT-6.3 Astra under the supervision of the author.
The Lean code and supplementary materials will be available at
\url{https://github.com/ChanYuxu/Recent-Progress-on--Domain-Theory}

\end{document}